# Global Maximum Power Point Tracking for Photovoltaic Systems under Partial Shading with Minimal Measurement Sets

Jen-Hao Teng, *IEEE Senior Member*, Han-Cheng Wu, Chun-Wei Cheng

***Abstract-* The power outputs of Photovoltaic Systems (PVSs) are often impacted by Partial Shading Conditions (PSCs), which create multiple peaks in the output characteristic curve. Traditional Maximum Power Point Tracking (MPPT) methods cannot avoid operating at Local Maximum Power Points (LMPPs) under PSCs, significantly reducing generation outputs. This paper proposes a novel and fast Global MPPT (GMPPT) for PVSs under PSCs using minimal measurement sets. The proposed GMPPT employs a segmental Predicting and Jumping (P&J) strategy to reduce the number of measurement sets acquired. In the predicting stage, the proposed GMPPT estimates PVS’s parameters and predicts the possible segment for the Global Maximum Power Point (GMPP). The jumping stage is then used to move the voltage to the possible GMPP segment. The P&J strategy is repeated until the actual GMPP segment is determined; thereafter, the GMPP can be readily tracked using the estimated PVS parameters. Experimental results demonstrate that the proposed method significantly reduces the measurement sets required for GMPPT. Therefore, it effectively reduces tracking time and loss while ensuring higher tracking accuracy for PVSs. Simulation results show that the proposed GMPPT can reduce the number of measurement sets by at least 30% and reduce tracking loss by approximately 19% across various PSCs, compared with a conventional method.**

## I. Introduction

Efficiently acquiring Photovoltaic System (PVS) data and monitoring power variations in real time enhances overall power generation performance. [1]. PVS’s output follows a nonlinear Power-Voltage (P-V) curve that varies depending on solar irradiance and ambient temperature. By acquiring and analyzing measurement data, it is possible to implement Maximum Power Point Tracking (MPPT). Numerous MPPT techniques have been developed for PVSs operating under uniform irradiance conditions [2]-[5]. Among these, the Perturbation and Observation (P&O) algorithm is one of the most widely commercialized methods due to its simplicity and ease of implementation. Reference [5] used the measured voltages and currents to estimate solar irradiance and temperature, enabling efficient MPPT calculation. The performance of a PVS is often degraded by Partial Shading Conditions (PSCs) caused by obstacles, which can drastically reduce its generation output. To counteract these effects, PV panels are equipped with parallel bypass diodes that help improve output under PSCs. However, this results in multiple Local MPPs (LMPPs) on the PVS output curve, complicating the identification of the Global MPP (GMPP) [6]-[8]. Traditional MPPT methods cannot avoid operating at LMPPs under PSCs, significantly reducing generation output. Therefore, an accurate and efficient GMPP Tracking (GMPPT) is crucial [7]-[28].

References [7] and [8] offer detailed reviews and comparisons of the GMPPT algorithms. GMPPT algorithms include advanced MPPT techniques derived from the P&O method, the incremental conductance method, the Beta method, and others [9]-[13]. Additionally, techniques based on metaheuristic algorithms, including genetic algorithms, grey wolf optimization, Particle Swarm Optimization (PSO), fuzzy logic inference systems, neural networks, Hermite interpolation, collaborative swarm algorithms, etc., have been widely proposed and implemented [14]-[23]. Although previous studies have demonstrated their effectiveness, the demand for extensive measurements still imposes a burden on the GMPPT controller. For example, [16] proposed an adaptive population size method for GMPPT. When the population size is 7, the total number of measurement sets can be reduced to 13 in two iterations. If the tracking interval for the measurement set acquisition and algorithm calculation is set to 1s, this indicates that [16] requires 13s to search the potential GMPP region. Afterward, the P&O algorithm is still needed to track the GMPP. Therefore, the industry generally employs P&O-based GMPPT methods due to their simplicity and efficiency. References [24]-[28] proposed parameter estimation methods based on PV panel measurements to accelerate MPPT; however, these methods have not yet investigated GMPPT performance under complex PSCs. Reference [29] built upon the approach in [5] and introduced the basic concept of GMPPT using a segmental Predicting and Jumping (P&J) strategy, but it lacks detailed derivations of the P&J strategy and comparisons with other techniques. It also did not include comprehensive experiments and simulations. Table I lists the summaries of GMPPT methods.

TABLE I
Summaries of Different GMPPT Methods.

| GMPPT | Summary |
| --- | --- |
| Traditional Algorithms [7]-[13] | These methods are simple and easy to implement; however, they exhibit slow dynamic response, greater tracking loss, and a tendency to fall into LMPP. |
| Meta-heuristic Algorithms [14]-[23] | These methods track GMPP via population iteration and multiple measurement sets, but they face challenges with reliability, convergence speed, and algorithmic complexity. |
| Parameter Estimation Algorithms [24]-[28] | These methods use parameter estimation to accelerate MPPT; however, their performance under complex PSCs has not yet been investigated. |
| P&J Algorithm [29] | The method presents the P&J strategy concept but lacks detailed derivations and comparisons. |

This work was supported by the Ministry of Science and Technology of Taiwan under Contract No. NSTC 114–2221–E–110–026 and No. NSTC 114–2218–E–110–004.

Jen-Hao Teng, Han-Cheng Wu, and Chun-Wei Cheng are with the Department of Electrical Engineering, National Sun Yat-Sen University, Kaohsiung, Taiwan (e-mail: jhteng@ee.nsysu.edu.tw; D123010014@g-mail.nsysu.edu.tw; m123010037@g-mail.nsysu.edu.tw).

This paper proposes a novel, fast GMPPT for PVSs under PSCs that uses minimal measurement sets. The proposed GMPPT uses a segmental P&J strategy to reduce the number of measurement sets acquired. In the predicting stage, the proposed GMPPT estimates the PVS’s parameters using the measured voltages and currents, along with the characteristic output function of a PVS, and identifies the possible GMPP segment. The jumping stage is then used to move the voltage to the possible GMPP segment. The P&J strategy is repeated until the actual GMPP segment is determined; thereafter, the GMPP can be readily tracked using the estimated PVS parameters. Experimental and simulation results demonstrate that the proposed GMPPT can track GMPP with minimal measurement sets and lower tracking loss. The novelties and contributions of the proposed method include the following:

- Derive an effective and efficient method for parameter estimation for PVSs.
- Propose a segmental P&J strategy to determine the possible GMPP segment.
- Track the GMPP with minimal measurement sets.
- Eliminate the need for expensive irradiance and temperature sensors in measurements.
- Ensure superior GMPPT performance in tracking accuracy, tracking loss, and tracking time.

## II. STATE AND PARAMETER ESTIMATION FOR PVSs

The states, including solar irradiance ($S$) and temperature ($T$), and parameters such as the ideality factor of the p-n junction ($A$), the semiconductor’s band-gap energy ($E_G$), etc., for a PVS can be estimated by the measured current ($I$) and voltage ($V$) sets [5], [29]. The proposed segmental P&J strategy uses the estimated PVS’s states and parameters to predict the possible GMPP segment. After the GMPP segment is determined, an efficient MPPT is used to maximize power within it. Equation (1) is the characteristic function of a PV panel.

$$
\begin{aligned}
I(S,T,N,V) = {} & \frac{S}{1000}(I_{scr} + K_0(T - T_r)) \\
& - I_{rr}(\frac{T}{T_r})^3 e^{\frac{E_G}{KA}(\frac{1}{T_r} - \frac{1}{T})}(e^{(\frac{qV}{KATN})} - 1)
\end{aligned} \tag{1}
$$

where $S$ (W/m²) is solar irradiance and $T$ (K) is the ambient temperature. $T_r$ (K) is the reference temperature, $N$ is the number of series cells in the panel. $K$ (J/K) is the Boltzmann constant, $K_0$ (mA/°C) is the temperature coefficient of short-circuit current. $E_G$ (J) is the energy band gap of the semiconductor and $q$ (C) is the charge of an electron. Furthermore, $I_{ph}$, $I_{rr}$, and $I_{scr}$ are the current source of photocurrent, reverse saturation current, and the short-circuit current at $T_r$, respectively.

It is worth noting that (1) is formulated based on the relatively simplified single-diode PV model. More comprehensive modeling approaches that explicitly incorporate series resistance ($R_s$) and shunt resistance ($R_{sh}$) can capture internal resistive losses and characterize the fine details of the I-V curve [30]. However, integrating these parameters introduces transcendental terms into the model equation, which generally requires extensive iterative processes to obtain analytical solutions. Since $R_s$ is typically extremely small and $R_{sh}$ is substantially large in practical PV panels, neglecting them is a widely adopted simplification that facilitates real-time implementation. Furthermore, as previously reported in the literature [5], omitting $R_s$ and $R_{sh}$ may lead to slight deviations between the mathematically estimated parameters and their true physical values; however, the parameter estimation algorithm exhibits an inherent self-compensating capability. The algorithm adaptively calibrates the estimated states to account for unmodeled resistive effects, ensuring that the final calculated P-V curve closely matches the actual one. Consequently, the MPP’s tracking accuracy can be fully maintained while minimizing computational overhead on low-cost microcontrollers.

The output power of a PV panel can be calculated by (2). For a PVS with multiple PV panels in series, the output power can be calculated by summing the individual panel powers (2).

$$
P(S,T,N,V) = V * I(S,T,N,V) \tag{2}
$$

The number of states and parameters in a PVS can be estimated from the number of measured voltage and current sets. For example, suppose only one measurement set ($V_1$, $I_1$) is acquired, and the temperature and other parameters are set as predefined values. Solar irradiance can be readily derived from (1) and estimated using (3).

$$
S = \frac{1000(I_1 + I_{rr}(\frac{T}{T_r})^3 e^{\frac{E_G}{KA}(\frac{1}{T_r} - \frac{1}{T})}(e^{(\frac{qV_1}{KATN})} - 1))}{(I_{scr} + K_0(T - T_r))} \tag{3}
$$

For more measurement sets, other states and parameters can be estimated. For example, if three measurement sets, ($V_1$, $I_1$), ($V_2$, $I_2$), ($V_3$, $I_3$), are acquired and used to estimate $S$, $T$, and $N$, the relationships for (1) can be expressed as

$$
\begin{aligned}
I_1 &= I(S,T,N,V_1) \\
I_2 &= I(S,T,N,V_2) \\
I_3 &= I(S,T,N,V_3)
\end{aligned} \tag{4}
$$

The Newton-Raphson method can be used to find the solution to (4) and is given by (5). In (5), $S_n$, $T_n$, and $N_n$ are the calculated $S$, $T$, and $N$ at the $n^{\text{th}}$ iteration, and the variations for $S$, $T$, $N$, $I_1$, $I_2$, and $I_3$ at the $n^{\text{th}}$ iteration are denoted by $\Delta S_n$, $\Delta T_n$, $\Delta N_n$, $\Delta I_{1,n}$, $\Delta I_{2,n}$ and $\Delta I_{3,n}$, respectively. Equation (5c) represents the Jacobian matrix.

$$
\begin{bmatrix} \Delta T_n \\ \Delta S_n \\ \Delta N_n \end{bmatrix} = [\mathbf{J}_n]^{-1} \begin{bmatrix} \Delta I_{1,n} \\ \Delta I_{2,n} \\ \Delta I_{3,n} \end{bmatrix} \tag{5a}
$$

$$
\begin{bmatrix} T_{n+1} \\ S_{n+1} \\ N_{n+1} \end{bmatrix} = \begin{bmatrix} T_n \\ S_n \\ N_n \end{bmatrix} + \begin{bmatrix} \Delta T_n \\ \Delta S_n \\ \Delta N_n \end{bmatrix} \tag{5b}
$$

$$
[\mathbf{J}_n] = \begin{bmatrix}
\dfrac{\partial I_1(S_n,T_n,N_n,V_1)}{\partial T} & \dfrac{\partial I_1(S_n,T_n,N_n,V_1)}{\partial S} & \dfrac{\partial I_1(S_n,T_n,N_n,V_1)}{\partial N} \\
\dfrac{\partial I_2(S_n,T_n,N_n,V_2)}{\partial T} & \dfrac{\partial I_2(S_n,T_n,N_n,V_2)}{\partial S} & \dfrac{\partial I_2(S_n,T_n,N_n,V_2)}{\partial N} \\
\dfrac{\partial I_3(S_n,T_n,N_n,V_3)}{\partial T} & \dfrac{\partial I_3(S_n,T_n,N_n,V_3)}{\partial S} & \dfrac{\partial I_3(S_n,T_n,N_n,V_3)}{\partial N}
\end{bmatrix} \tag{5c}
$$

$$
\begin{bmatrix} \Delta I_{1,n} \\ \Delta I_{2,n} \\ \Delta I_{3,n} \end{bmatrix} = \begin{bmatrix} I(S_n,T_n,N_n,V_1) - I_1 \\ I(S_n,T_n,N_n,V_2) - I_2 \\ I(S_n,T_n,N_n,V_3) - I_3 \end{bmatrix} \tag{5d}
$$

The partial differential terms can be easily derived. For example, the partial differential term of (1) for $N$ can be written as

$$\frac{\partial I(S,T,N,V)}{\partial N} = I_{rr} \frac{e^{\left(-\frac{E_G}{KA}\left(\frac{1}{T}-\frac{1}{T_r}\right)\right)}}{AKN^2T_r^3} e^{\left(\frac{qV}{KATN}\right)} VqT^2 \tag{6}$$

Applying (5), $S$, $T$, and $N$ values can be iteratively computed until they fall below the specified tolerance. The estimated $S$, $T$, and $N$ are used for the proposed GMPPT. It is worth noting that $N$ in a PV panel can be treated as a constant determined during manufacturing. However, PSCs introduce nonuniform solar irradiances across the panels, producing effects analogous to those of variations in $N$. Therefore, considering $N$ can improve the accuracy of the calculated output powers. Moreover, if only two measurement sets are acquired, $S$ and $N$, or $S$ and $T$, can be estimated by deleting the corresponding row and column in (5). The parameters shown in (1) can also be calibrated with more measurement sets. More measurement sets can enhance estimation accuracy; however, they will decrease tracking performance. After thoroughly estimating $S$, $T$, and $N$, the operating voltage of MPP can be computed through (7), and the maximum power can be calculated by (2) with the MPP voltage.

$$\frac{\partial P(S,T,N,V)}{\partial V} = 0 \tag{7}$$

In terms of computational time, although the proposed parameter estimation appears slightly complex and requires the Newton-Raphson method, it only involves computing a 2x2 or 3x3 matrix at most. In microcontroller implementations, the matrix calculations in the proposed method can be performed with simple numerical methods, and the exponential calculations can be accelerated using a lookup table and interpolation. These commonly used numerical computation techniques in the industry can efficiently reduce computational efforts. Besides, the proposed parameter estimation requires only voltage and current measurements, does not require additional hardware, such as temperature sensors, and does not increase the cost of the existing MPPT circuitry.

The effectiveness of the proposed mathematical model for parameter estimation of a PVS has been verified in [5]. To further demonstrate the influence of the number of measurement sets on estimation accuracy, Fig. 1 provides the P-V curves of a PVS at 30℃ under a PSC. In Fig. 1, the “Actual P-V Curve” represents a measured reference baseline, which can be obtained using an accurate PV simulator or provided directly by the manufacturer. The estimations for $S$, $S$ and $N$, and $S$, $T$, and $N$ are denoted by the $S$, $SN$, and $STN$ estimations, respectively, for simplicity. Figs. 1(a), 1(b), and 1(c) are P-V curves of one, two, and three measurement sets for $S$, $SN$, and $STN$ estimations, respectively. In Fig. 1, $MPP^A$, $MPP_S^E$, $MPP_{SN}^E$, and $MPP_{STN}^E$ are the actual MPP and the MPPs calculated by the $S$, $SN$, and $STN$ estimations, respectively. Using $STN$ estimation as an example, three measurement sets are acquired first; then, the $STN$ parameters can be calculated by (5) iteratively. After the $STN$ parameters are estimated, the estimated P-V curve in Fig. 1(c) can be obtained by (1) and (2). Finally, the voltage at the MPP can be computed using (7), and the power at the MPP can be calculated using (2) with the $STN$ parameters and the voltage at the MPP straightforwardly. Fig. 1 indicates that the P-V curve of $STN$ estimation is closest to the actual P-V curve in the estimated segment. $SN$ estimation can also achieve good results. $S$ estimation is the fastest, with relatively poorer curve fitting, since only one set of measurements is required. The power tracking accuracies of the estimated GMPPs for $S$, $SN$, and $STN$ in Fig. 1 are 97.8%, 99.5%, and 100.0%, respectively. It is worth noting that the 100.0% accuracy for the $STN$ estimation is due to rounding to one decimal place, as the highly precise calculated value is 99.99%. These results clearly demonstrate high tracking accuracy and show that incorporating $N$ estimation further improves the accuracy of the calculated output power. This improvement is particularly significant in PVSs with multiple series-parallel connections, where PSCs make the impact of $N$ on power estimation more pronounced. To reduce the number of measurement sets in the proposed segmental P&J strategy, $S$ or $SN$ estimation is first used to efficiently identify the GMPP segment, followed by $STN$ estimation to track the GMPP precisely.

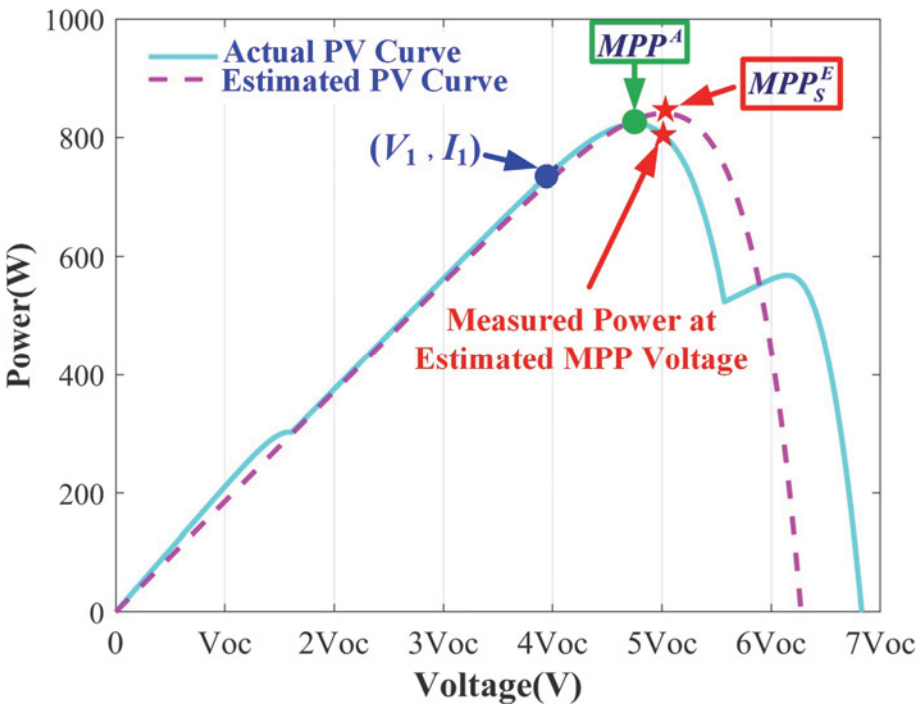

(a) $S$ estimation

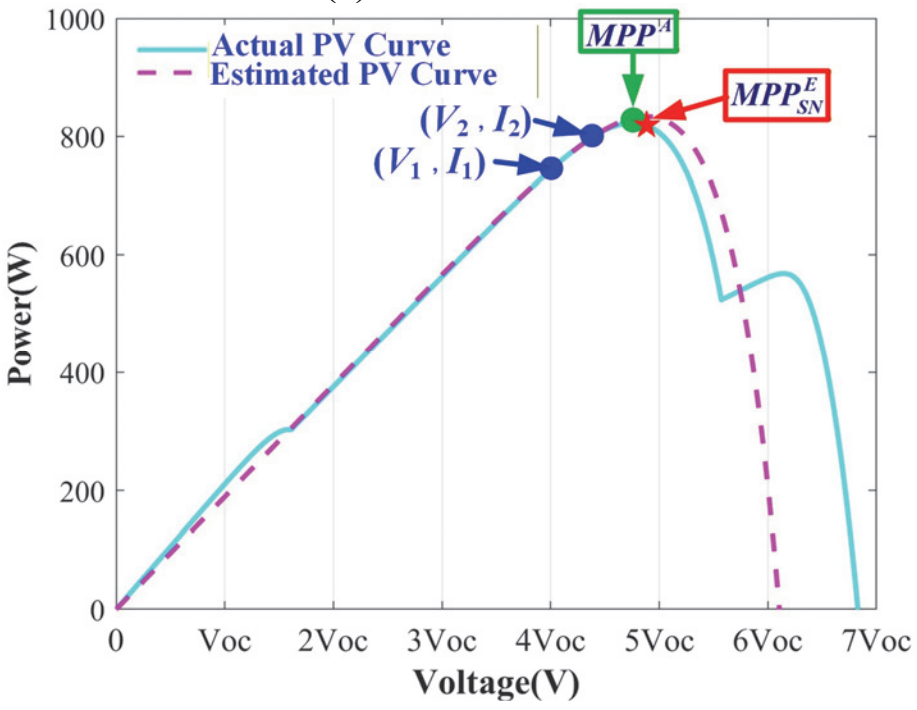

(b) $SN$ estimation

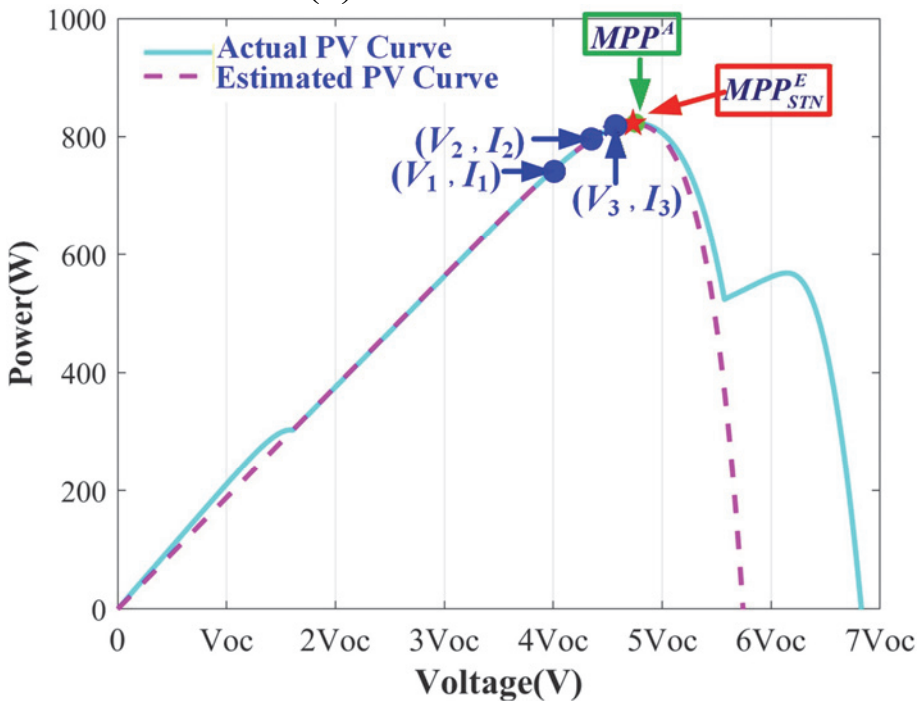

(c) $STN$ estimation

Fig. 1. Accuracy comparisons of P-V curves using different estimations.

## III. PROPOSED SEGMENTAL P&J STRATEGY AND GMPPT

This section discusses the proposed segmental P&J strategy and GMPPT. An example is also simulated to demonstrate the performance of the proposed method.

### *A. Proposed Segmental P&J Strategy*

Fig. 2 illustrates the P-V curves of a PVS comprising seven serially connected PV panels under a PSC, divided into voltage segments based on the open-circuit voltage ($V_{OC}$) of a PV panel. Since the actual P-V curve of a PVS is unknown, accurately predicting the GMPP segment is particularly important. The standard-rated solar irradiance of a PV panel is defined as 1000 $W/m^2$ under International Standard Test Conditions (STC); therefore, this value is used as the starting point for this paper. Therefore, the solar irradiance for each PV panel is assumed to be its rated value, i.e., 1000 $W/m^2$. Using a higher irradiance value as the starting point does not affect the validity of the proposed P&J strategy.

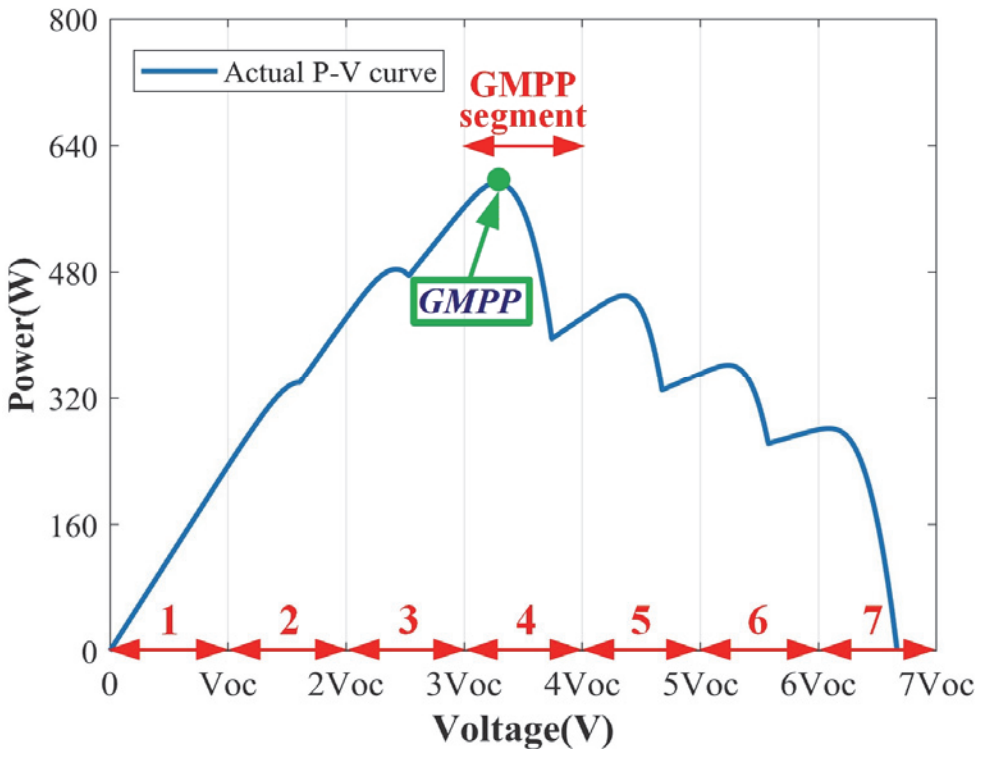

Fig. 2. Segments for the P-V curve of a PVS under a PSC.

The initial vector of solar irradiance for PV panels can be represented as

$$\mathbf{S}^{INT} = [1000 \quad 1000 \quad 1000 \quad 1000 \quad 1000 \quad 1000 \quad 1000] \tag{8}$$

where $\mathbf{S}^{INT}$ is the initial guess for the segmental solar irradiance vector of PV panels.

As illustrated in Fig. 3, two measurement sets, $(V_1^{Seg7}, I_1^{Seg7})$ and $(V_2^{Seg7}, I_2^{Seg7})$, from segment 7 are acquired, allowing for the estimation of $S$ and $N$ using (5). The calculated $S$ for Segment 7 is then updated to the segmental solar irradiance vector and expressed as

$$\mathbf{S}^{CAL} = \left[1000 \quad 1000 \quad 1000 \quad 1000 \quad 1000 \quad 1000 \quad S^{Seg7}\right] \tag{9}$$

where $\mathbf{S}^{CAL}$ is the estimated segmental solar irradiance vector.

In the predicting stage, the I-V and P-V curves, derived from the estimated $S$ and $N$, using (1) and (2), are shown in Fig. 3(a) and Fig. 3(b), respectively. Since the solar irradiance values for the other segments are unknown and assumed to be 1000 $W/m^2$, the predicted I-V and P-V curves for those segments can also be calculated using (1) and (2), respectively. The dotted green and red lines in Fig. 3 are the calculated and predicted curves, respectively. The maximum power corresponding to the estimated solar irradiance of segment 7 and the maximum power for the other segments can be determined using (7) and denoted in Fig. 3. In Fig. 3, $(V_{SN,MPP}^{Seg7}, I_{SN,MPP}^{Seg7})$ and $P_{SN,MPP}^{Seg7}$ are the estimated MPP voltage and current set, and the maximum power for segment 7 using the $SN$ estimation, and $(V_{MPP}^{LHS}, I_{MPP}^{LHS})$ and $P_{MPP}^{LHS}$ are the estimated MPP voltage and current set and maximum power for the left-hand segments of segment 7 using (9). Fig. 3(b) indicates that the maximum power of segment 7 is less than the predicted maximum power in the left-hand segments; therefore, there may be a GMPP in the left-hand segments by the predicting stage. The jumping stage is then used to move the voltage to the possible GMPP segment. From Fig. 3(b), it can be observed that the possible GMPP segment is in segment 6; consequently, the voltage is moved to segment 6 by the jumping stage, and the P&J strategy is repeated there.

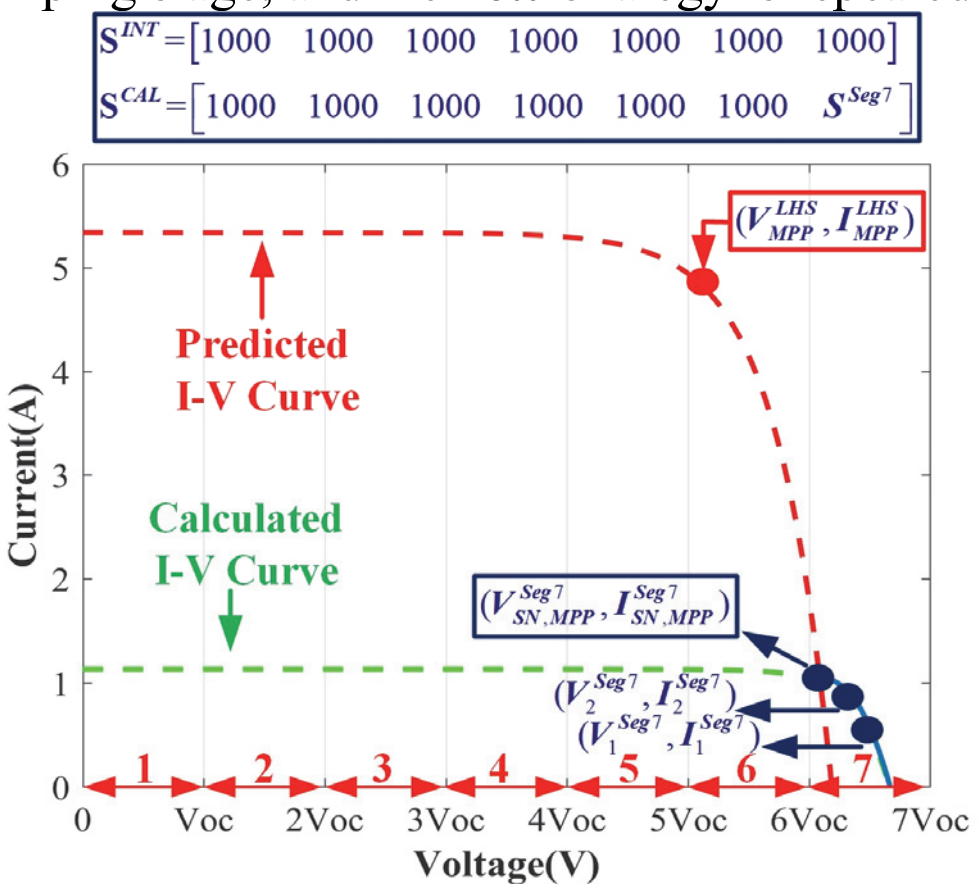

(a) I-V curve

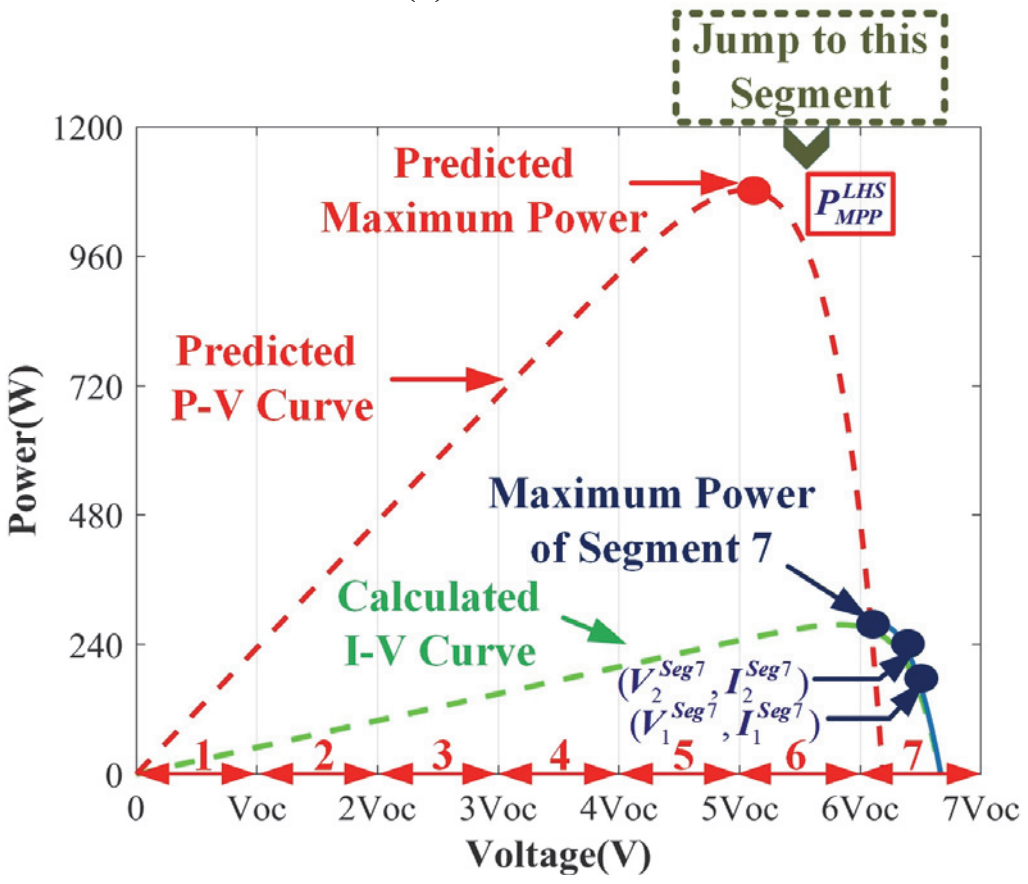

(b) P-V curve

Fig. 3. Calculated and predicted P-V and I-V curves for segment 7.

Fig. 4 illustrates the P-V and I-V curves of GMPP segment determination while the segmental P&J strategy has been performed thrice. In Fig. 4, the power at $V_{SN,MPP}^{Seg4}$, i.e. $P_{SN,MPP}^{Seg4}$, is larger than the power at $V_{MPP}^{LHS}$, i.e. $P_{MPP}^{LHS}$. Fig. 4 also indicates that there is no potential GMPP in the left-hand segments; therefore, the GMPP is located in segment 4. The proposed P&J strategy is based on comparing the calculated maximum power in the current segment with its potential maximum power, estimated at a solar irradiance of 1000 $W/m^2$. In the predicting strategy, Fig. 4 is used to estimate the maximum potential power of the left-hand segments. If the calculated maximum power of the current segment is lower than the predicted potential, it indicates that a higher power may exist in the left-hand segments. Consequently, the P&J strategy jumps to the left-hand segments to identify the potential GMPP segment. Conversely, if the calculated maximum power of the current segment exceeds the expected potential, it indicates that no higher power exists in the left-hand segments, allowing the GMPP segment to be determined. After the GMPP segment is determined, one more measurement set is acquired, and the $STN$ estimation in (5) and maximum power calculation in (7) are used to track the maximum power in the GMPP segment across the three measurement sets, $(V_1^{Seg4}, I_1^{Seg4})$, $(V_2^{Seg4}, I_2^{Seg4})$, and $(V_3^{Seg4}, I_3^{Seg4})$. Finally, the global maximum power, $P_{STN,MPP}^{G}$, is tracked. Fig. 5 shows the flowchart of the proposed GMPPT with the segmental P&J strategy.

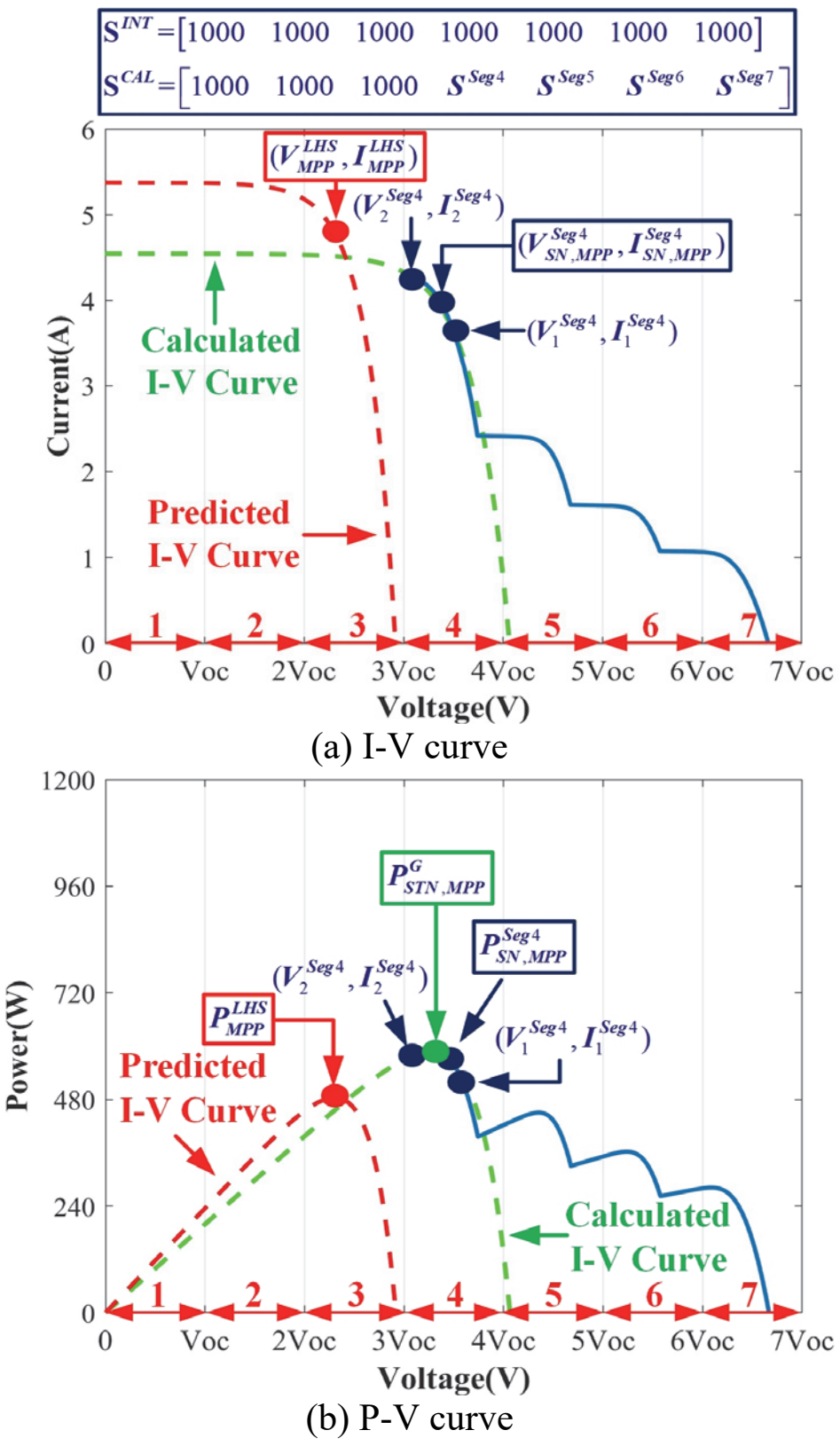

Fig. 4. GMPP segment determination by proposed segmental P&J strategy.

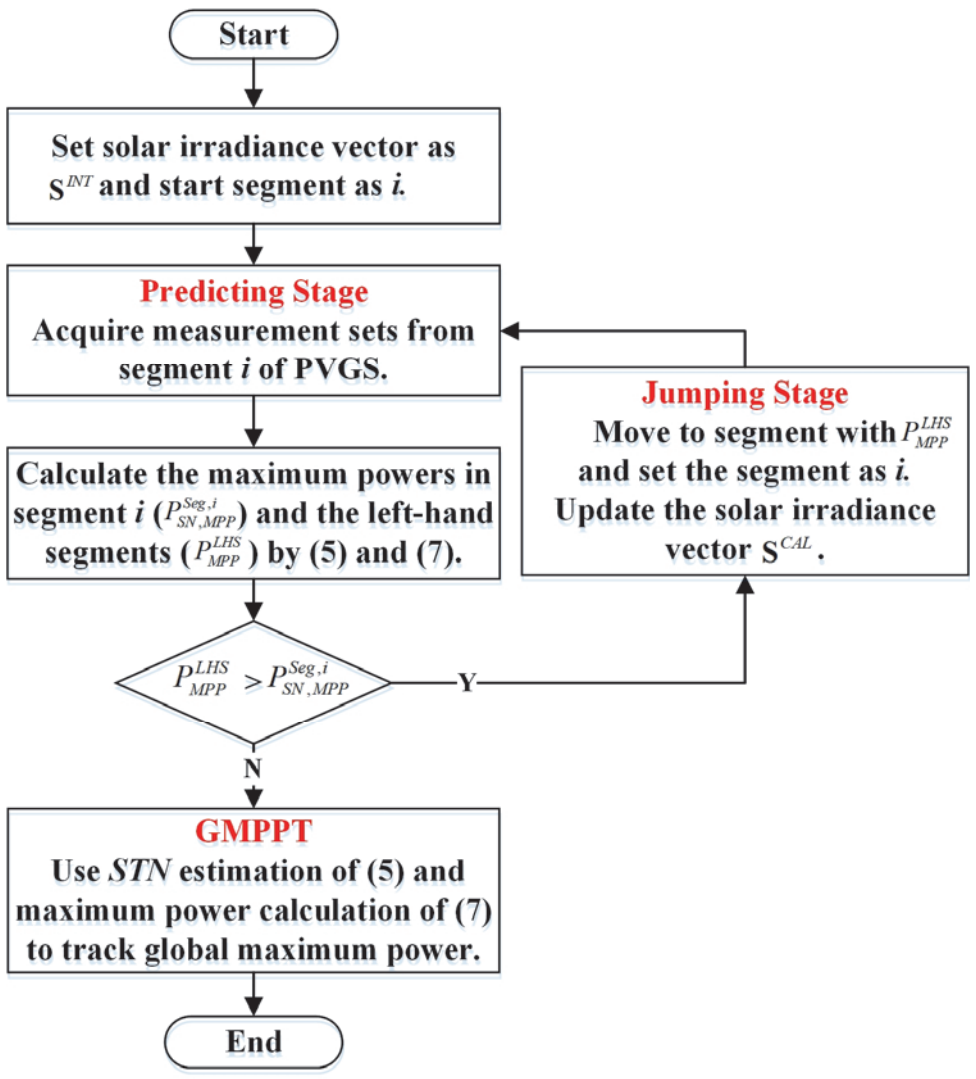

Fig. 5. Flowchart of the proposed GMPPT with segmental P&J strategy.

As shown in Fig. 5, the solar irradiance vector is initially set to $\mathbf{S}^{INT}$, and the measurement sets are then acquired for parameter estimation of the PVS. The number of segments is determined based on the series connection of PV panels. Therefore, if the number of PV panels in series for a PVS is $N_{PVS}$, the number of segments is $N_{PVS}$. The voltage range for each segment is set to the PV panel's open-circuit voltage. In the P&J strategy, two measurement sets are acquired for *SN* estimation in each segment; however, *S* estimation can replace *SN* estimation to enhance the efficiency of GMPP segment determination with a single measurement set. According to the estimated parameters in $\mathbf{S}^{CAL}$, the maximum powers in Segment *i* and the left-hand segments can be calculated using (5) and (7), respectively, and the predicting stage can check whether there is a GMPP in the left-hand segments. The jumping stage is then used to shift the voltage to the possible GMPP segment if the maximum power is available in the left-hand segments. If there is no maximum power in the left-hand segments, the *STN* estimation by (5) and the maximum power calculation by (7) are used to track the GMPP. Detailed accuracy comparisons of *S* and *SN* estimations for determining the GMPP segment will be investigated in Section IV.

## *B. Simulated Example & Performance Comparisons*

A PVS with seven PV panels, each rated at 170W, connected in series, is simulated to demonstrate the performance of the proposed GMPPT. Given the low probability that the last segment encounters the GMPP under PSCs, the proposed segmental P&J strategy recommends starting from segment 6. The P-V curves are simulated at 30℃ under a PSC, where the solar irradiances of 1000$W/m^2$, 1000$W/m^2$, 900$W/m^2$, 800$W/m^2$, 700$W/m^2$, 400$W/m^2$, and 200$W/m^2$ are applied to the PV panels. Fig. 6 illustrates the procedures of the proposed GMPPT with a segmental P&J strategy. $GMPP^{A}$ indicates the actual GMPP, with a power of 665.36W. In Fig. 6, the “Actual P-V curve” represents the measured P-V curve obtained with an accurate PV simulator, which is unknown to the microcontroller in advance and is plotted here solely as a reference. The chronological sequence of the proposed method is as follows: First, in the predicting stage shown in Fig. 6(a), two actual measurement sets are acquired from segment 6. Subsequently, *SN* estimation is utilized to derive the “Calculated P-V curve” and its local maximum power within the current segment, i.e., $P_{SN,MPP}^{Seg6}$. Next, by updating (9) for the unmeasured left-hand segments, the “Predicted P-V curve” and the potential GMPP for the left-hand segments, $P_{MPP}^{LHS}$, are simultaneously predicted. As shown in Fig. 6(a), since $P_{SN,MPP}^{Seg6}$ is lower than $P_{MPP}^{LHS}$, the voltage jumps to the predicted potential GMPP segment, namely segment 5. The P&J strategy is then repeatedly executed in segments 5 and 4, and the corresponding simulations are shown in Figs. 6(b) and 6(c), respectively. As observed in Fig. 6(c), $P_{SN,MPP}^{Seg4}$ is higher than the newly predicted $P_{MPP}^{LHS}$, indicating that no higher potential GMPP exists in the remaining left-hand segments. Based on these calculated segmental powers, segment 5 is conclusively identified as the true GMPP segment.

After the GMPP segment is identified, the *STN* estimation and maximum power calculation are performed using three measurement sets to precisely track the maximum power in segment 5, as illustrated in Fig. 6(d). The proposed P&J GMPPT does not require searching all segments. As shown in Fig. 6(c), the potential GMPP segment can be determined by a simple logical comparison between the calculated segmental power and the predicted power, thereby avoiding extensive searches over a wide voltage range and efficiently tracking the GMPP. Additionally, the proposed P&J strategy can optionally adopt *S* estimation based on a single measurement set to further accelerate GMPPT, with the tracking process being identical to that shown in Fig. 6.

Table II lists the estimated solar irradiance ($W/m^2$) and MPP power (W) of each segmental P&J. From Table II, it can be seen that the segmental P&J strategy using the *S* and *SN* estimations can determine the correct GMPP segment and maximum power in this PSC. The maximum powers tracked by the *S* and *SN* estimations are 665.36W, close to the actual

GMPP power of 665.37W. The $SN$ estimation in Fig. 6 requires 6 measurement sets to determine the GMPP segment. The proposed GMPPT then acquires an additional measurement set to track GMPP using the $STN$ estimation and finally adjusts the GMPP voltage. Therefore, the total number of measurement sets for the proposed GMPPT with the segmental P&J strategy using the $SN$ estimation is 8. If the tracking time interval is 1s, the total execution time is 8s. The $S$ estimation requires 3 measurement sets to determine the GMPP segment. The proposed GMPPT then acquires two additional measurement sets to track GMPP using the $STN$ estimation and finally moves to the GMPP voltage. Therefore, the total number of measurement sets for the proposed GMPPT with the segmental P&J strategy using the $S$ estimation is 6, and the total execution time is 6s.

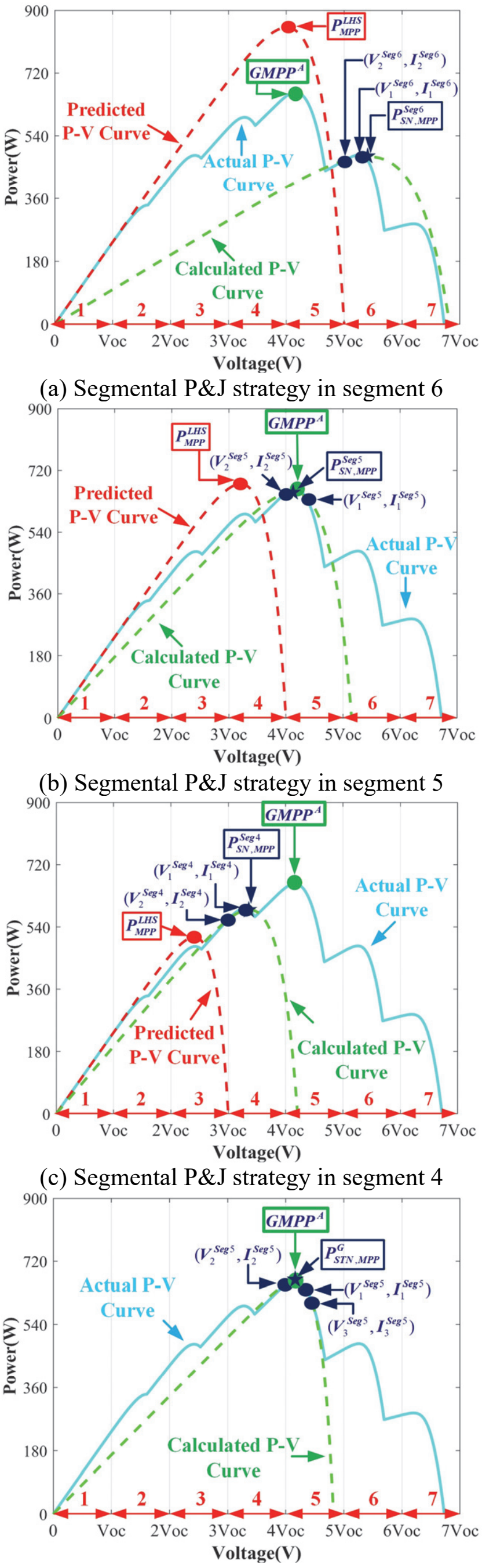

(a) Segmental P&J strategy in segment 6

(b) Segmental P&J strategy in segment 5

(c) Segmental P&J strategy in segment 4

(d) Track GMPP by $STN$ estimation

Fig. 6. Simulated results of proposed segmental P&J and GMPPT.

For further comparisons. Fig. 7 illustrates the concepts of other state-of-the-art GMPPT algorithms. Fig. 7(a) illustrates the segmentation search method proposed in [9], where the PVS consists of seven series-connected PV panels, and 8 measurement sets were suggested in [9] to determine the potential GMPP segments. Fig. 7(b) illustrates the adaptive PSO-based GMPPT proposed in [16], with a population size of 7 and 13 measurements spanning two iterations to explore the potential GMPP segment. Fig. 7(c) illustrates the dynamic scanning method proposed in [23], which involves 250 high-speed, continuous measurement sets spanning a wide range of the P-V curve to identify the potential GMPP segment. If the tracking interval is set to 1s, the search times for the potential GMPP segment in [9], [16], and [23] are 8s, 13s, and 250s, respectively. It is worth noting that all three methods require initiating the P&O algorithm once the potential GMPP voltage segment has been determined to track the GMPP. As shown in Fig. 7, the required number of measurement sets in [16] and [23] is significantly higher than that of the proposed GMPPT, resulting in longer tracking time and greater tracking loss. Given its simplicity, efficiency, and the fewer measurement sets required, this paper uses the GMPPT proposed in [9] as a basis for comparison.

TABLE II
TRACKING PROCEDURES FOR PROPOSED GMPPT

| | SEGMENTAL P&J W. $S$ ESTIMATION | | SEGMENTAL P&J W. $SN$ ESTIMATION | |
| --- | --- | --- | --- | --- |
| | $S$ (W/M$^2$) | MPP POWER (W) | $S$ (W/M$^2$) | MPP POWER (W) |
| SEGMENT 6 | 539.23 | 514.5 | 422.17 | 480.39 |
| SEGMENT 5 | 790.49 | 655.62 | 753.49 | 656.29 |
| SEGMENT 4 | 850.43 | 568.73 | 827.61 | 590.08 |
| **GMPPT** | **665.36W** | | **665.36W** | |

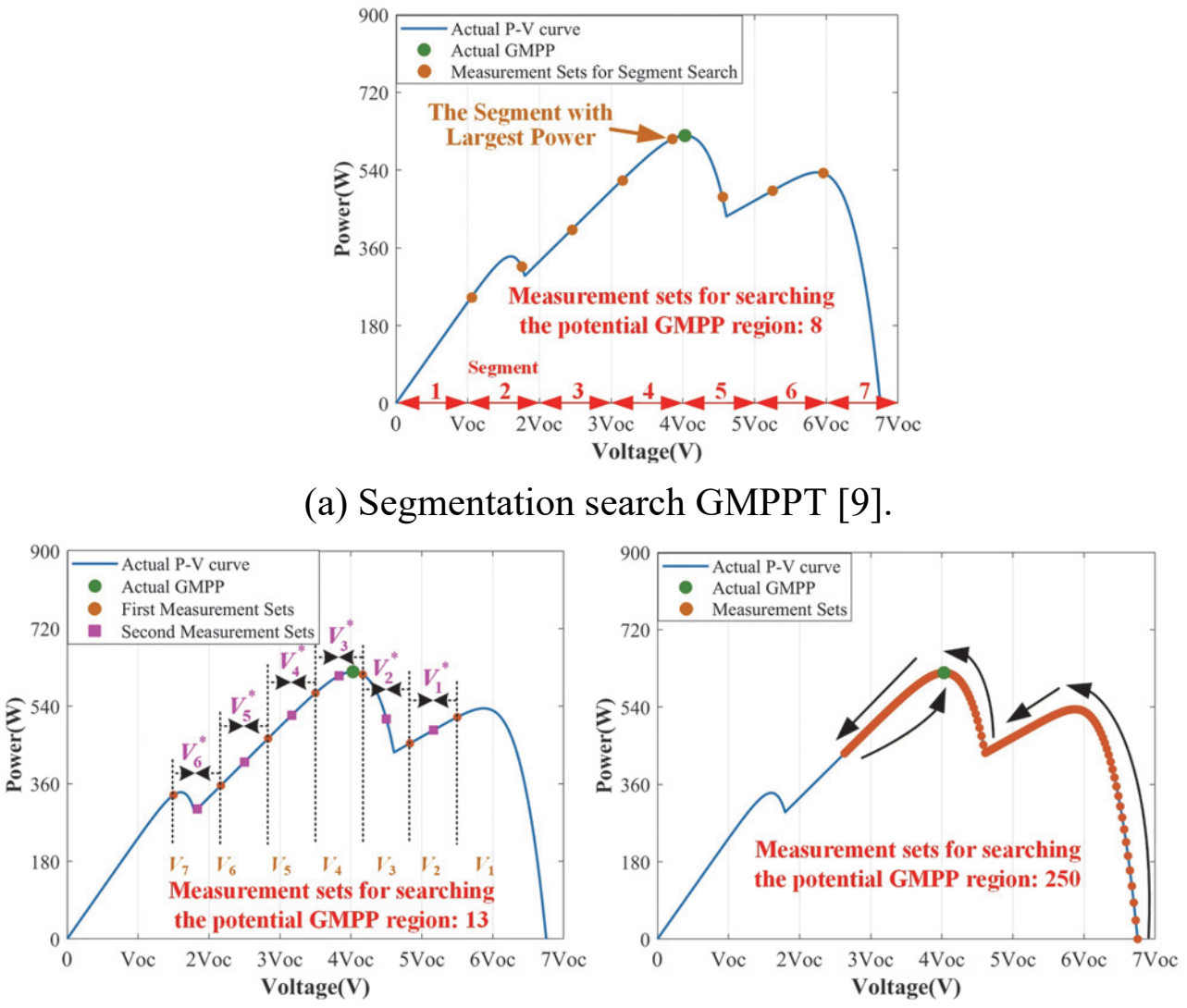

(a) Segmentation search GMPPT [9].

(b) Adaptive PSO GMPPT [16].

(c) Dynamic scanning GMPPT [23].

Fig. 7. Concepts of other GMPPT algorithms.

To avoid an excessively long tracking time in [9], the P&O tracking voltage interval is set to 3 V, and the maximum number of measurement sets for [9] and [16] is 15. Fig. 8 illustrates the tracking power and losses of the proposed GMPPT with the segmental P&J strategy, as well as those of the GMPPT methods proposed in [9] and [16], with red areas indicating the tracking losses. The tracking losses for the proposed GMPPT using $S$- and $SN$-estimation-based segmental determination in 15s are 396.84W-s and 657.42W-s, respectively. Reference [9] requires a fixed 8s to search for potential GMPP segments, resulting in a tracking loss of 1754.07 W-s over 15s. Reference [16] requires 13s to determine the GMPP segments, with a tracking loss of 2110.69 W-s in 15s. Fig. 8 indicates that the proposed GMPPT effectively reduces tracking loss.

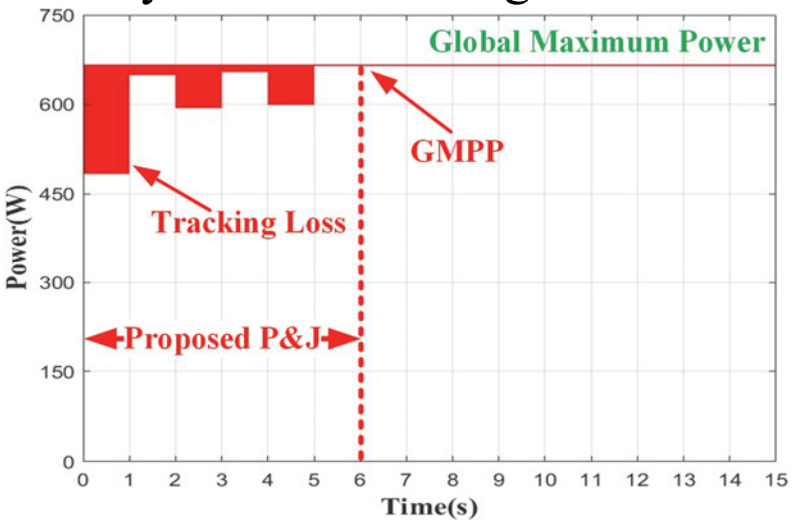

(a) Proposed GMPPT using *S* estimation.

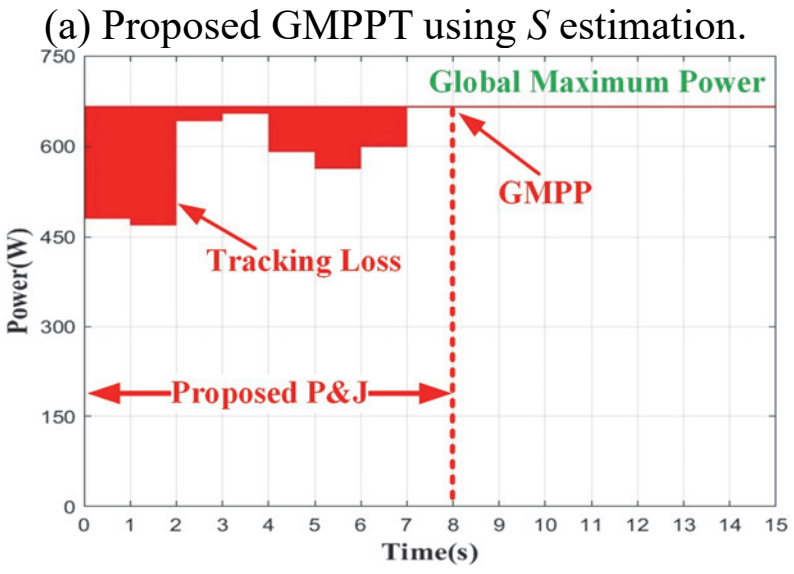

(b) Proposed GMPPT using *SN* estimation.

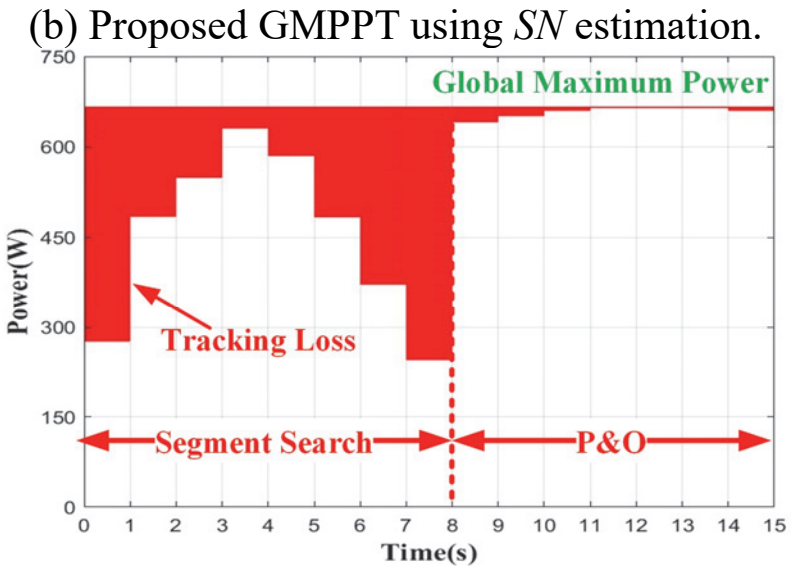

(c) GMPPT proposed in [9].

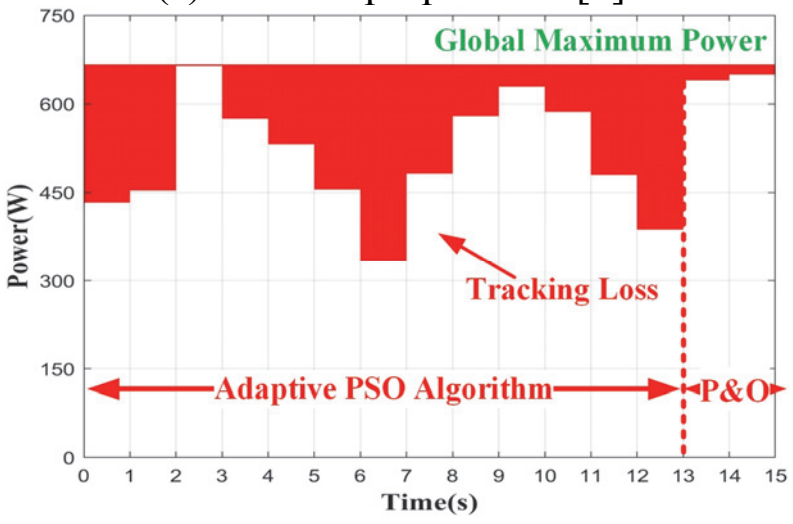

(d) GMPPT proposed in [16].

Fig. 8. Tracking power and loss comparisons.

In addition to the series connection, typical array configurations for a PVS include Series-Parallel (SP), Total-Cross-Tied (TCT), and SP-TCT configurations [6]-[8]. The total output powers of different PVS configurations can also be calculated by summing the results from (2). The calculated power outputs under PSCs are similar to those shown in Fig. 6, and the proposed method can be used to determine the GMPP without modification.

## IV. EXPERIMENTAL AND SIMULATION RESULTS

The proposed method can be applied to both series-connected and series-parallel-connected PV configurations. To clearly illustrate the characteristics of the proposed GMPPT algorithm, the experimental and simulation results presented in this paper focus on a series-connected PV configuration. A PVS with 7 PV panels in series is used in the experiments and simulations. A PV panel, manufactured by Hanwha SolarOne [31] with a rated power of 170W, an open circuit voltage of 43.8V, and a short-circuit current of 5.36A, is used. The voltage and current at the MPP for the PV panel are 35.0V and 4.86A, respectively. Consequently, the rated power, open-circuit voltage, short-circuit current, MPP voltage, and MPPT current for the PVS are 1190.7W, 306.6V, 5.36A, 245.0V, and 4.86A, respectively. The tracking time interval is 1.0s, and the tracking voltage interval for P&O is 3V. The maximum tracking time is set to 15s.

### *A. Experimental Results*

Fig. 9 illustrates the experimental architecture and hardware, including the PVS simulator, electronic load, boost converter, sampling circuit for acquiring measurement sets, driving circuit for the boost converter’s power switch, and microcontroller. As shown in Fig. 9(a), the Chroma 62050H-600S [32] is used as a PV simulator to generate the P-V characteristics and output power of the PVS, ensuring experimental reproducibility and meaningful comparisons. The sampling circuit comprises a differential amplifier and a Hall-effect sensor to acquire voltage and current data. A boost converter is used for energy conversion, while a microcontroller monitors the power variations under the P&J strategy and controls the DC converter to execute GMPPT. The Chroma 603108A [32] is a programmable electronic load used to emulate the rated load conditions during the experiments. Fig. 9(b) illustrates the I-V and P-V curves of the PVS under a PSC at 25℃, where the solar irradiances are 1000 $W/m^2$, 1000 $W/m^2$, 900 $W/m^2$, 700 $W/m^2$, 600 $W/m^2$, 400 $W/m^2$, and 300 $W/m^2$. GMPP’s voltage, current, and watt are 184.67V, 3.134A, and 578.8W, respectively.

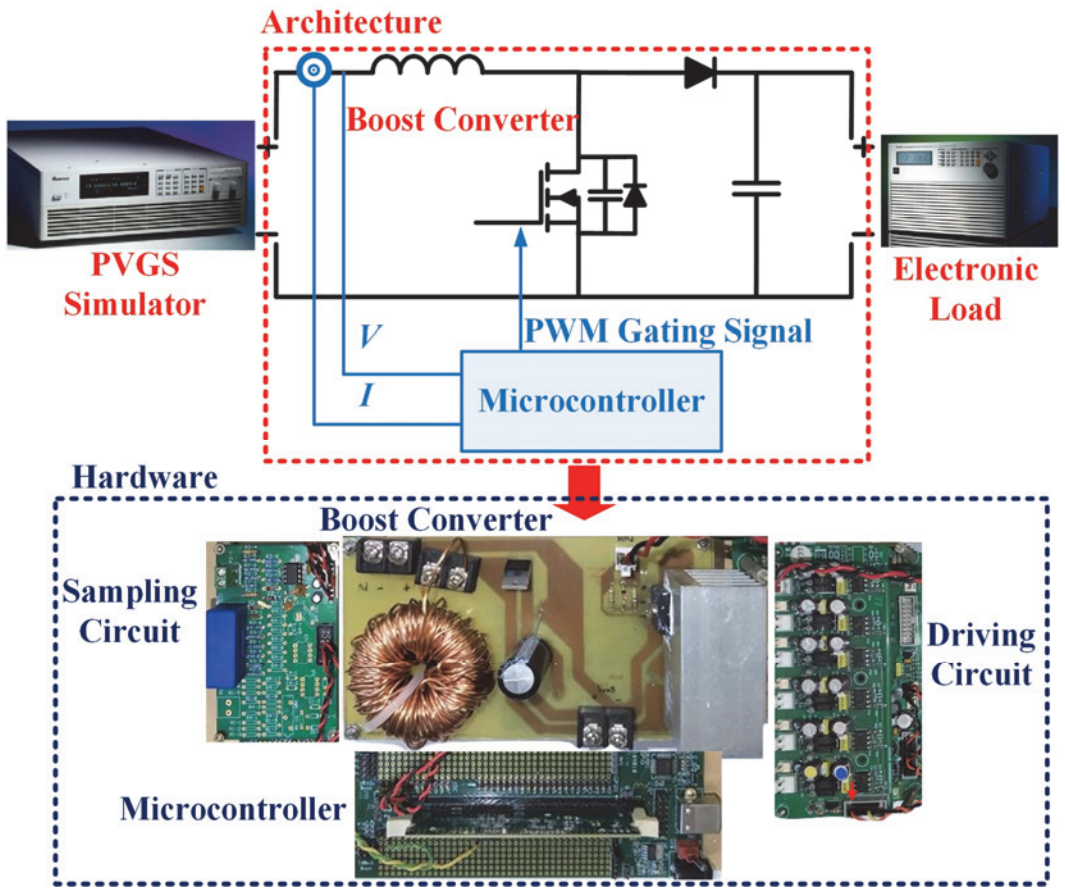

(a) Experimental configuration

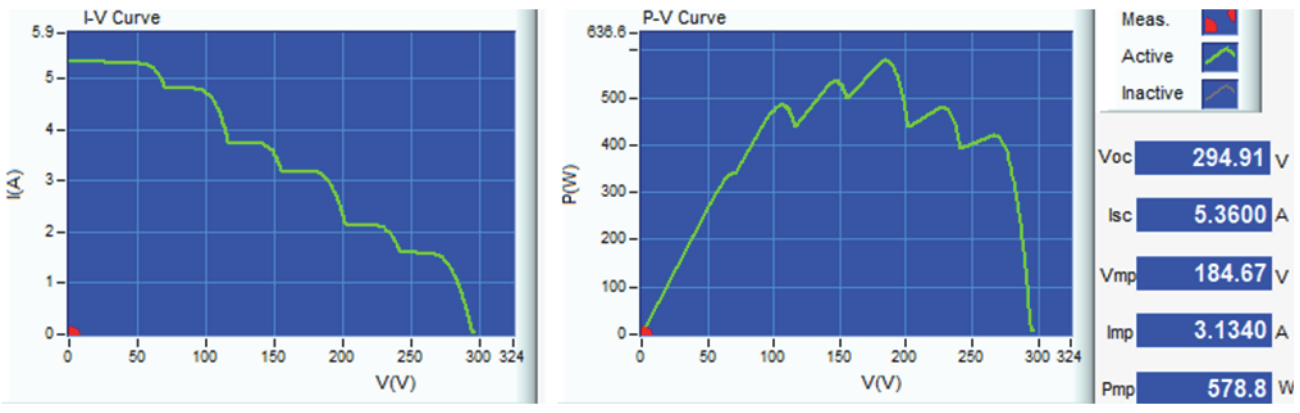

(b) I-V and P-V curves under a PSC

Fig. 9. Experimental platform and setting.

According to the GMPPT method proposed in [9], 8 measurement sets are acquired over a wide range of voltage. The P&O is then executed in the segment with the largest power to track the GMPP. Fig. 10(a) illustrates the experimental voltage, current, and power waveforms for the GMPPT proposed in [9]. Fig. 10(b) shows the tracking accuracy. It can be seen that the numbers of measurement sets for the segmentation search and P&O are 8 and 7, respectively. Therefore, the tracking time for GMPP is 15s. The tracking accuracy is 99.8%, i.e., 577.50W. Fig. 11 illustrates the procedures of the proposed GMPPT with the segmental P&J strategy utilizing the *SN* estimation. Fig. 11(a) indicates that the P&J strategy takes 6 measurement sets to determine that the GMPP is in segment 5. The proposed GMPPT then acquires an additional measurement set to track GMPP using *STN* estimation, and then proceeds to the GMPP voltage. Therefore, the total number of measurement sets is 8, and the execution time is 8s. Fig. 11(b) shows that the tracking accuracy is 99.8%, i.e., 577.52W.

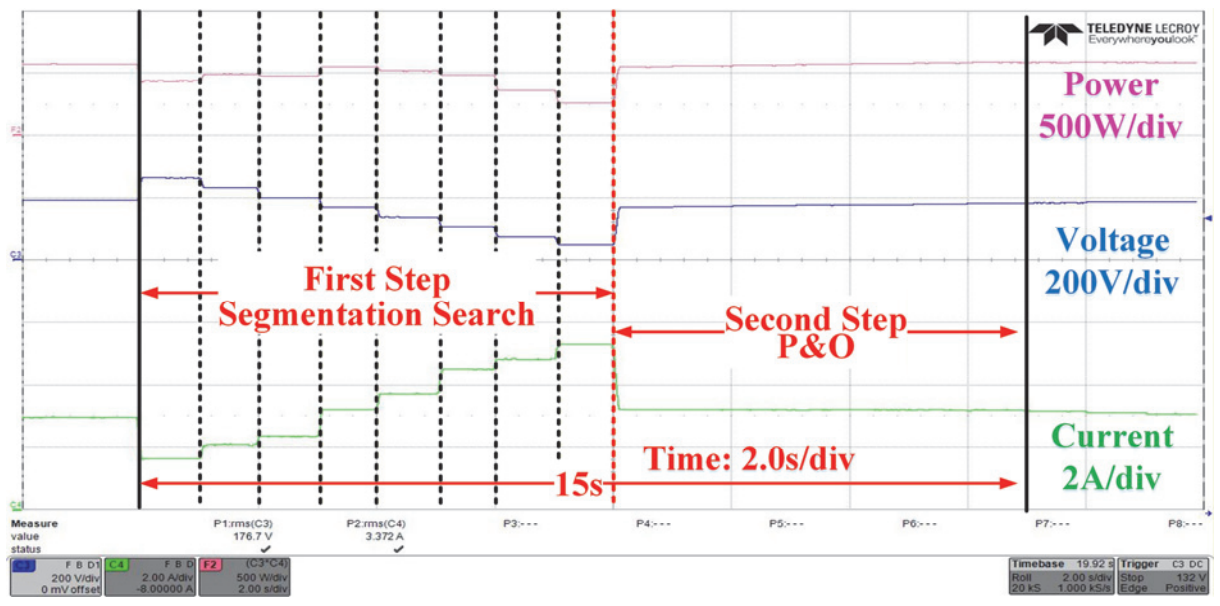

(a) Tracking waveforms

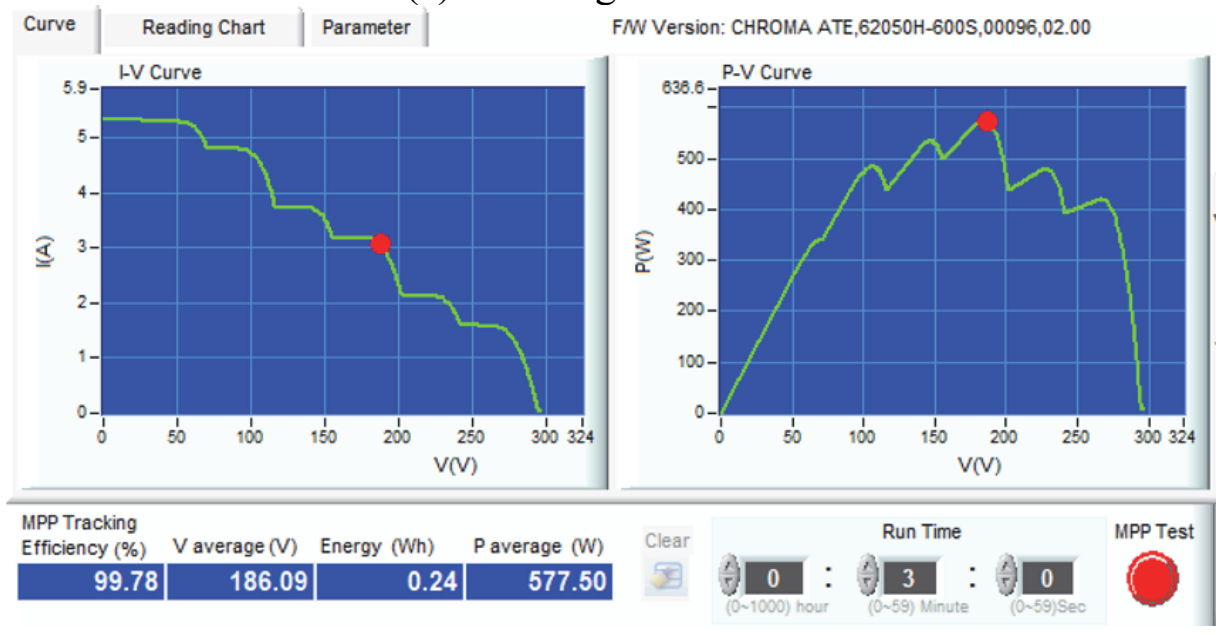

(b) Tracking accuracy.

Fig. 10. GMPPT procedures and results of [9].

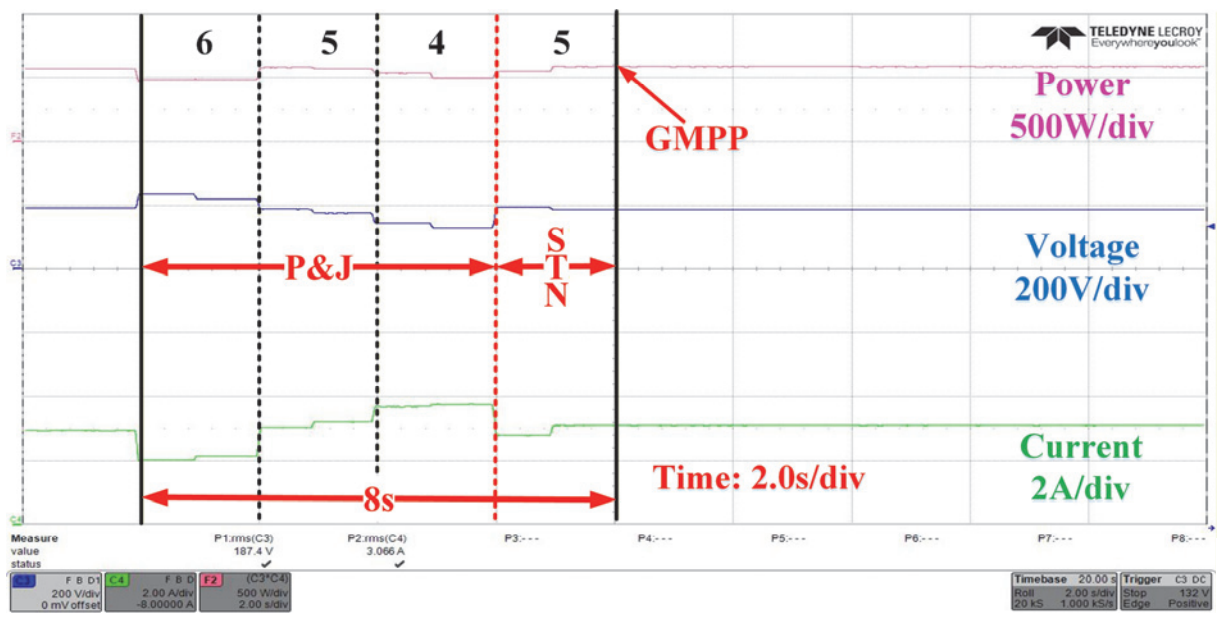

(a) Tracking waveforms

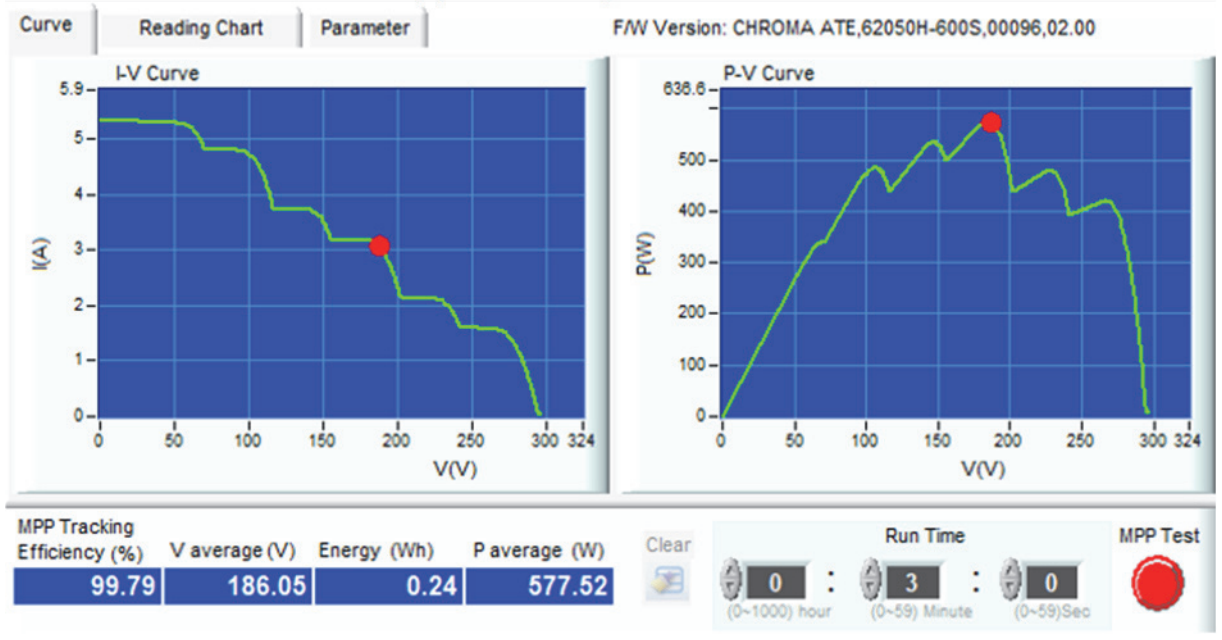

(b) Tracking accuracy

Fig. 11. Proposed GMPPT w. segmental P&J strategy using *SN* estimation.

Fig. 12 illustrates the procedures of the proposed GMPPT with the segmental P&J strategy, utilizing the *S* estimation. From Fig. 12(a), it can be seen that the segmental P&J acquires 3 measurement sets to determine that the GMPP is in segment 5. The proposed GMPPT then acquires two additional measurement sets to track GMPP using the *STN* estimation and proceeds to GMPP voltage. Therefore, the total number of measurement sets is 6. Fig. 12(b) shows that the tracking accuracy is 99.7%, i.e., 576.76W. Figs. 12-14 demonstrate that the proposed GMPPT method exhibits superior tracking efficiency and minimal tracking loss, while maintaining high tracking accuracy with fewer measurement sets. Table III lists the estimated parameters of the proposed GMPPT with the segmental P&J strategy.

It is important to note the impact of measurement uncertainty on the proposed GMPPT method. In practical applications, the acquired $(V, I)$ measurement sets are subject to inherent uncertainties arising from sensor tolerances (e.g., Hall-effect sensors and differential amplifiers), environmental noise, and the quantization errors of the microcontroller’s ADC. These measurement uncertainties could, in theory, propagate through the Newton-Raphson method, affecting the accuracy of the calculated MPP. To mitigate this, low-pass filtering techniques are implemented in the sampling circuit to suppress high-frequency hardware noise. Furthermore, the parameter estimation algorithm exhibits robust mathematical convergence, ensuring that minor uncertainties in the acquired measurements do not lead to significant deviations in the estimated GMPP segment. As shown by the experimental data in Fig. 11 and Fig. 12, despite practical measurement uncertainties, the proposed method consistently achieves a remarkable tracking accuracy of over 99.6%.

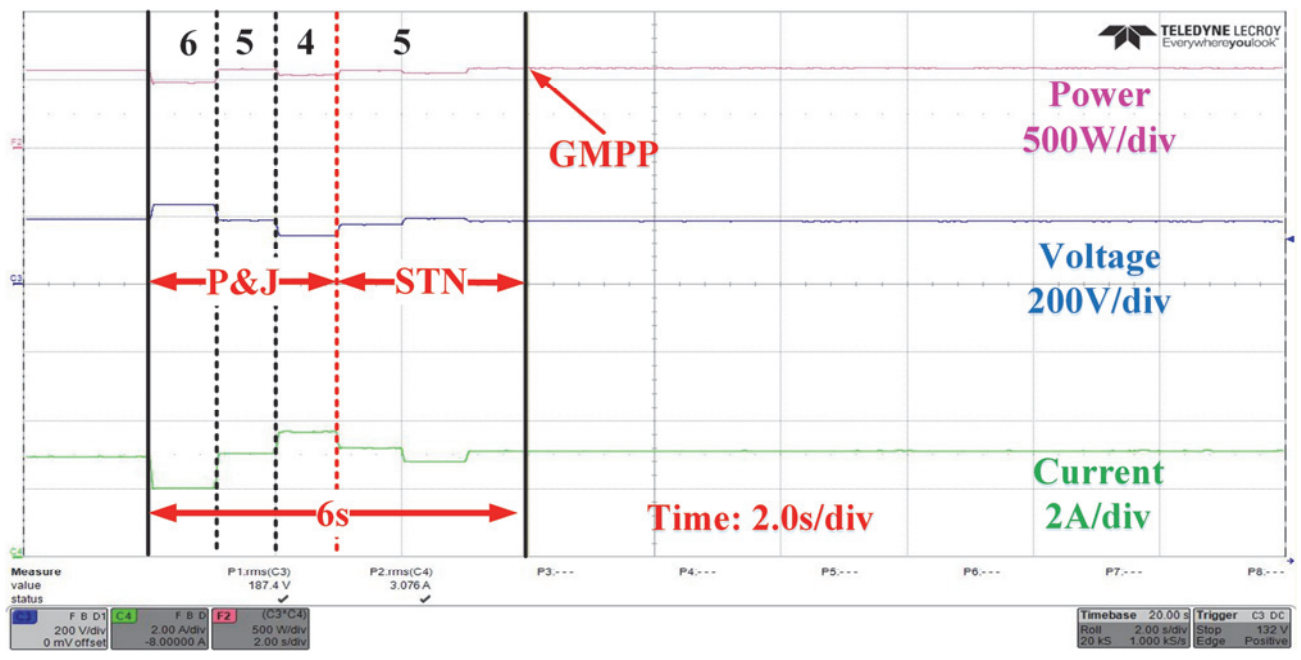

(a) Tracking waveforms

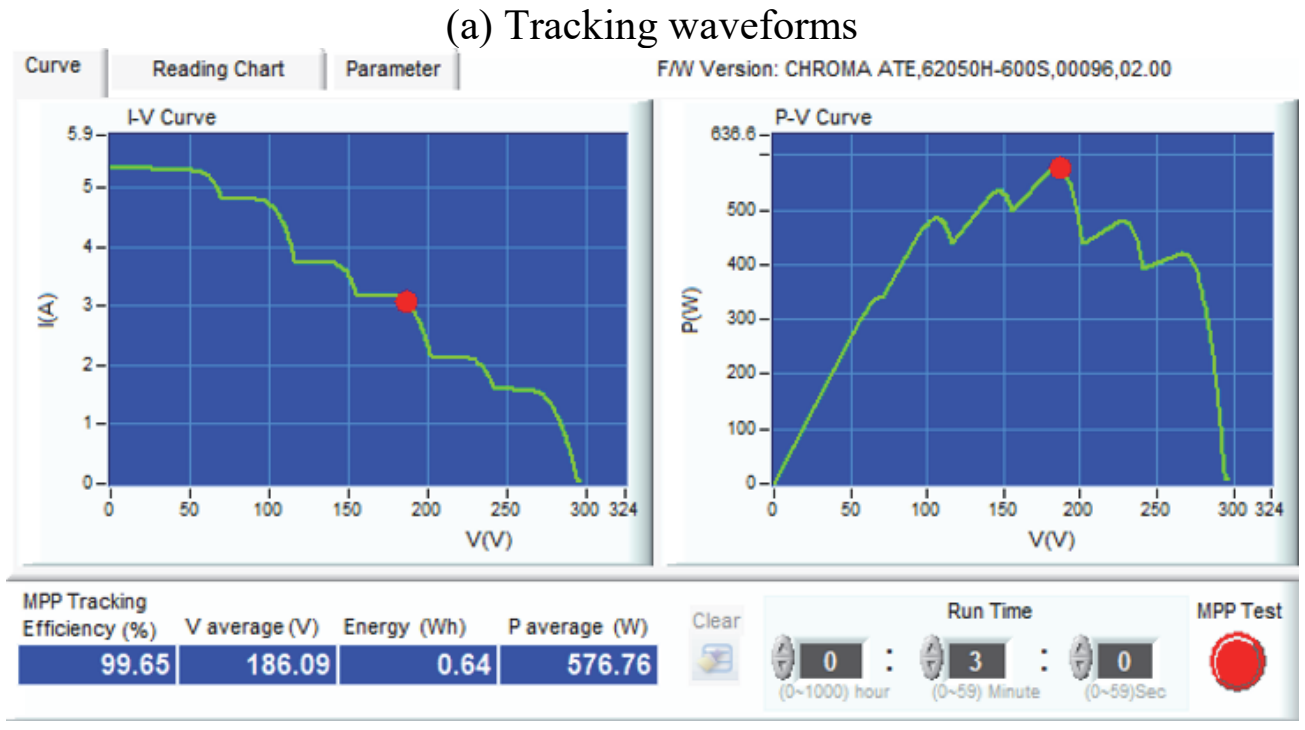

(b) Tracking accuracy

Fig. 12. Proposed GMPPT w. segmental P&J strategy using *S* estimation.

TABLE III
Tracking Procedures for Proposed GMPPT

| | SEGMENTAL P&J W. *S* ESTIMATION | | SEGMENTAL P&J W. *SN* ESTIMATION | |
|---|---|---|---|---|
| | $S$ ($W/m^2$) | MPP POWER (W) | $S$ ($W/m^2$) | MPP POWER (W) |
| SEGMENT 6 | 434.69 | 470.37 | 438.23 | 476.47 |
| SEGMENT 5 | 638.28 | 569.05 | 603.59 | 583.22 |
| SEGMENT 4 | 713.78 | 549.12 | 705.62 | 578.05 |
| **GMPPT** | **576.76W** | | **577.52W** | |

## *B. Simulation Results*

Because it is difficult to experimentally verify tracking performance across various PSCs, the effectiveness of the proposed GMPPT is further verified through simulations. In the following simulations, the solar irradiance of each PV panel ranges from 100 $W/m^2$ to 1000 $W/m^2$ in increments of 100 $W/m^2$, resulting in 10 possible levels. Therefore, the PVS with 7 PV panels in series has 11440 different PSC combinations. Solar irradiance may not vary in increments of 100 $W/m^2$ in real-world conditions. In this paper, the simulation uses stepwise solar irradiance variations of 100 $W/m^2$ to construct representative, analytically tractable scenarios. The analyzed cases include solar irradiances transits from 900 $W/m^2$ to 100 $W/m^2$, from 500 $W/m^2$ to 200 $W/m^2$, and so on. Lower-solar-irradiance cases are also simulated to validate the effectiveness of the proposed GMPPT algorithm under both abrupt and gradual irradiance changes. Fig. 13 is the P-V and I-V curves of PSC combinations at 30℃. The 11,400 simulated scenarios cover diverse PS patterns. This comprehensive coverage enables a robust assessment of the GMPPT’s performance across diverse scenarios. Moreover, the temperature and solar irradiance used in the simulations differ from their theoretical values. It is worth noting that even within a single PV panel, solar irradiance and temperature may not be uniform. More detailed analysis and investigation will be conducted in future work.

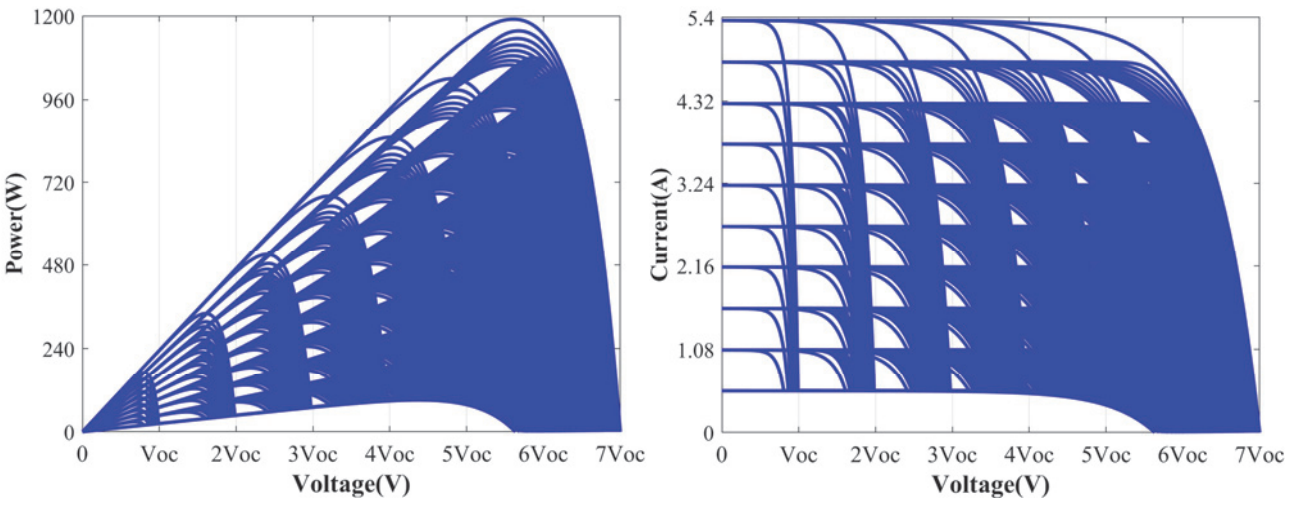

(a) P-V curve. (b) I-V curve.

Fig. 13. P-V and I-V curves of possible PSCs for simulations.

The accuracy of GMPP segment determination, as well as the total tracking time and loss for GMPP, demonstrates the superiority of different methods. The accuracy of GMPP segment determination is calculated by

$$Acc_{GMPP}^{Seg} = \frac{N_{PSC}^{Seg}}{N_{PSC}} \text{x} 100\% \tag{10}$$

where $Acc_{GMPP}^{Seg}$ is the accuracy of GMPP segment determination. $N_{PSC}$ and $N_{PSC}^{Seg}$ are the numbers of PSC combinations and determining the correct GMPP segment, respectively.

The total number of measurement sets and loss for GMPP can be expressed as

$$TN_{GMPP} = \sum_{i=1}^{N_{PSC}} TN_{GMPP}^{i} \tag{11a}$$

$$TL_{GMPP} = \sum_{i=1}^{N_{PSC}} TL_{GMPP}^{i} \tag{11b}$$

where $TN_{GMPP}$ and $TL_{GMPP}$ are the total number of measurement sets and losses for all PSCs, respectively. $TT_{GMPP}^{i}$ and $TL_{GMPP}^{i}$ are the number of measurement sets and loss for the $i^{th}$ PSC, respectively.

When P&O tracks the GMPP, a steady-state perturbation error occurs. Therefore, the maximum tracking time is set to 15s to avoid overestimating the tracking time and loss. Equation (11b) calculates the tracking loss using the same method as that shown in Fig. 8. Table IV presents the simulation results for the accuracy of GMPP segment determination and the total number of measurement sets and loss for the GMPP in [9] and the proposed GMPPT using segmental P&J with *S* and *SN* estimations. Table IV indicates that the proposed segmental P&J using the *SN* estimation has slightly higher accuracy in determining the GMPP segment. The accuracy of GMPP segment determination is 78.4%. The proposed GMPPT, using segmental P&J with *S* estimation, requires minimal measurement sets but yields slightly lower accuracy in GMPP segment determination. There are some misjudgments in the segment determination. One of the main reasons is that solar irradiance varies by 100 $W/m^2$, which may cause the maximum powers in adjacent segments to be too close together, leading to segment misjudgment. Fig. 14 shows the P-V curve of the PVS under a PSC with solar irradiances of 1000 $W/m^2$, 1000 $W/m^2$, 1000 $W/m^2$, 1000 $W/m^2$, 700 $W/m^2$, 400 $W/m^2$, and 200 $W/m^2$. From Fig. 14, the actual GMPP falls within segment 5, with a maximum power of 683.98W. The maximum power estimated by the proposed GMPPT is 680.40W in segment 4. Note that the maximum powers of segments 4 and 5 are very close, which may lead to misjudgment, but the tracking loss is insignificant.

TABLE IV
SIMULATION RESULTS FOR DIFFERENT PSC COMBINATIONS

| | $Acc_{GMPP}^{Seg}$ (%) | $TN_{GMPP}$ | $TL_{GMPP}$ (KW-S) |
|---|---|---|---|
| GMPP PROPOSED IN [9] | 77.3 | 171600 | $14.27×10^3$ |
| GMPP W. *S* ESTIMATION | 71.5 | 78851 | $5.37×10^3$ |
| GMPP W. *SN* ESTIMATION | 78.4 | 120644 | $11.60×10^3$ |

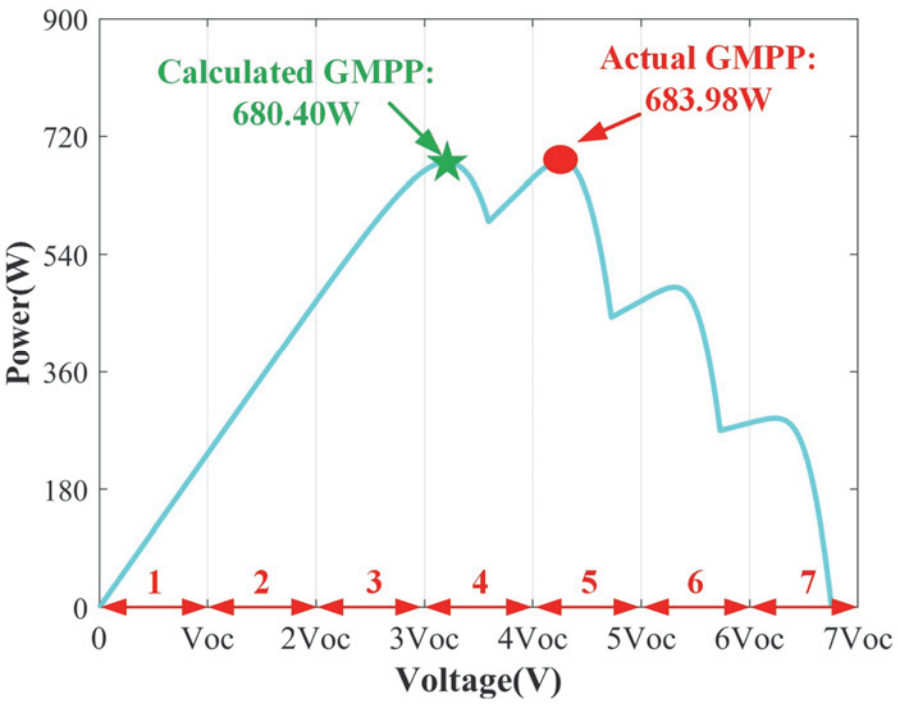

Fig. 14. P-V curve with close maximum powers in the adjacent segments.

The total number of measurement sets for the proposed GMPPT using segmental P&J with *S* estimation is 78,851, corresponding to an average of approximately 6.89 measurement sets per run. The total number of measurement sets for the proposed GMPPT using P&J with *SN* estimation is 120,644, corresponding to an average of approximately 10.54 measurement sets per run. If the tracking time interval is 1.0s, the total tracking losses for the proposed GMPPT with the segmental P&J strategy using *S* and *SN* estimations are $5.37×10^3$kW-s and $11.6×10^3$kW-s, respectively. Compared with the GMPPT proposed in [9], the proposed GMPPT reduces the measurement sets by approximately 54% and 30%, and the total tracking loss by approximately 62% and 19% when using the segmental P&J strategy and *S* and *SN* estimations, respectively. Experimental and simulation results demonstrate that the proposed GMPPT, incorporating a segmental P&J strategy and *S* estimation, better balances efficiency and accuracy. In practice, only a few cells in a PV panel are shaded, especially in cases involving animal droppings. This condition reduces the PV panel’s power output and is directly correlated with the shading level. Consequently, compared with other PV panels, it can be treated as an equivalent irradiance in a PSC combination. In both experimental and simulation scenarios, different irradiance levels are applied to individual panels within the PVS, thereby encompassing most PSC scenarios. The results confirm the effectiveness of the proposed P&J strategy and demonstrate the superior performance of the GMPPT approach.

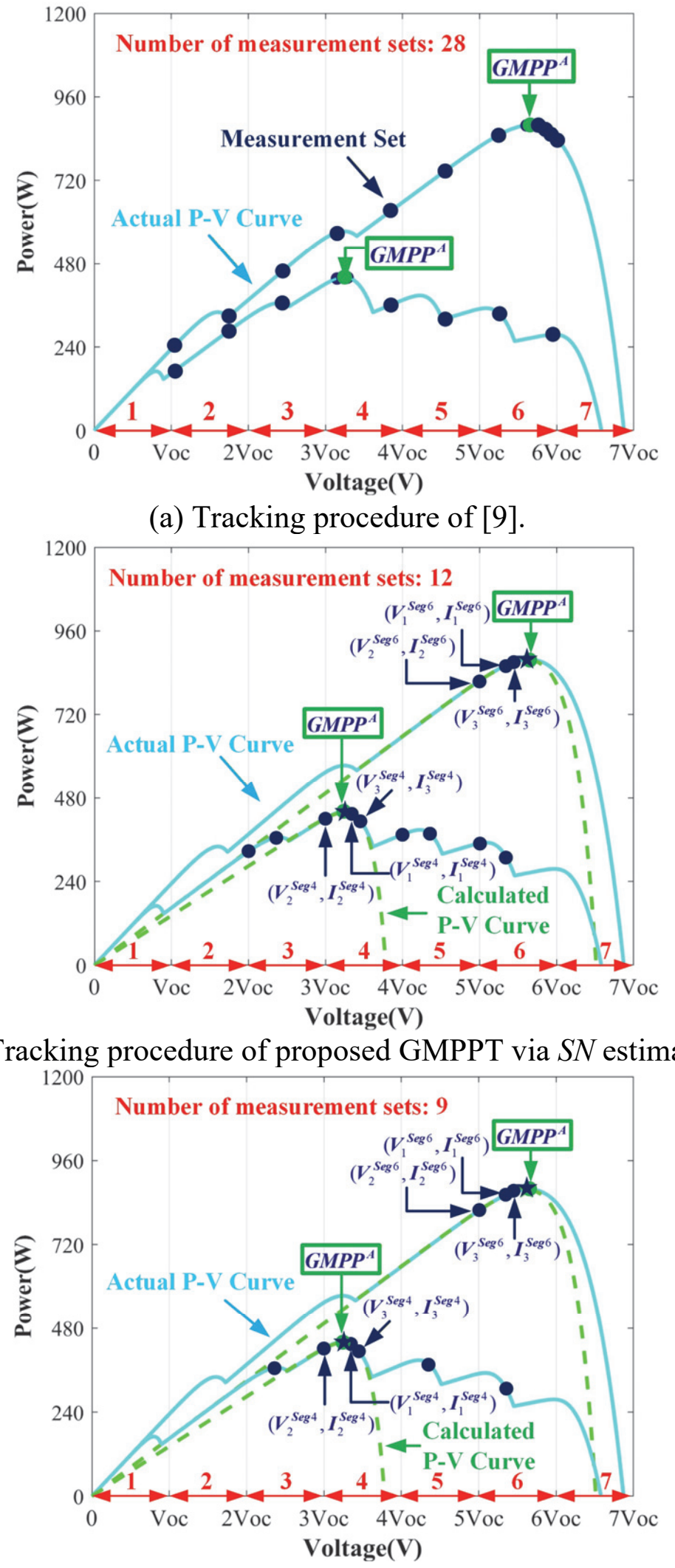

(a) Tracking procedure of [9].

(b) Tracking procedure of proposed GMPPT via *SN* estimation

(c) Tracking procedure of proposed GMPPT via *S* estimation

Fig. 15. Tracking procedures under solar irradiance variations.

Under rapidly changing irradiance conditions, the proposed GMPPT with the segmental P&J strategy still demonstrates high-efficiency tracking performance. The solar irradiances of the PVS vary from [1000 $W/m^2$, 1000 $W/m^2$, 800 $W/m^2$, 800 $W/m^2$, 700 $W/m^2$, 700 $W/m^2$, 700 $W/m^2$] to [1000 $W/m^2$, 700 $W/m^2$, 700 $W/m^2$, 600 $W/m^2$, 400 $W/m^2$, 300 $W/m^2$, 200 $W/m^2$] instantaneously. The corresponding actual GMPP powers of the PVS, denoted as $GMPP^A$, are 878.05 W and 440.64 W before and after the solar irradiance variations, respectively. Fig. 15 compares the dynamic tracking procedures. Each measurement set for the GMPPT tracking procedure is marked in Fig. 15. As shown in Fig. 15(a), Ref. [9] searches for 8 measurement sets over a wide voltage range and tracks the GMPP through the P&O method, utilizing 7 and 5 measurement sets before and after the solar irradiance variations, respectively. Consequently, the complete tracking procedure, including both pre- and post-solar irradiance variations, requires 28 measurement sets. Fig. 15(b) illustrates the proposed GMPPT based on *SN* estimation. For the initial solar irradiance, 2 measurement sets are required for segment determination, and a total of 3 are needed to track the GMPP. Following changes in solar irradiance, the P&J strategy employs 4-segment searches, yielding 9 measurement sets to track the GMPP, for a total of 12 in the complete tracking procedure. Fig. 15(c) represents the proposed GMPPT based on segmental P&J with *S* estimation. Under the initial solar irradiance condition, 1 measurement set is required for segment determination, and a total of 3 measurement sets are needed to track the GMPP. Following changes in solar irradiance, 6 measurement sets are used to fully track GMPP. Thus, the total number of acquired measurement sets is 9. Fig. 15 shows that the proposed method effectively reduces the number of measurement sets to 12 or 9 under varying solar irradiance levels, compared with 28 in [9]. Table V summarizes the tracking performance of different methods shown in Fig. 15. It is worth noting that some tracking performances for the proposed method are presented as 100.0% due to rounding to one decimal place, reflecting values that are exceptionally close to the actual maximum power (e.g., 99.97% and 99.98%). Simulation results indicate that the proposed GMPPT can adapt to various environmental conditions.

TABLE V
TRACKING PERFORMANCES UNDER *S* VARIATIONS

| | GMPP IN [9] | GMPP W. *SN* ESTIMATION | GMPP W. *S* ESTIMATION |
|---|---|---|---|
| TRACKING ACCURACY BEFORE *S* CHANGE | 99.9% | 100.0% | 100.0% |
| TRACKING ACCURACY AFTER *S* CHANGE | 99.9% | 100.0% | 100.0% |
| TOTAL NUMBER OF MEASUREMENT SETS | 28 | 12 | 9 |

## V. CONCLUSIONS

This paper proposed a novel and fast GMPPT based on a segmental P&J strategy. In the predicting stage, the proposed GMPPT estimated PVS’s parameters using measured voltages and currents and predicted the possible GMPP segment. The jumping stage was then used to move the voltage to the candidate GMPP segment, after which the GMPP could be tracked using *STN* estimation. This method significantly reduces the number of measurement sets, thereby lowering the tracking time and loss. Experimental results demonstrated the effectiveness of tracking GMPP and minimizing tracking loss while maintaining high accuracy. Simulation results with different PSC combinations showed that the proposed GMPPT accurately determines GMPP segmentation and achieves lower tracking loss with minimal measurement sets. Future work will evaluate the effects of solar irradiance and temperature variations on individual PV cells within a panel, as well as the impact of specific PSC patterns on the performance of the proposed GMPPT. Further experiments and simulations across various PVS configurations will also be conducted to validate the proposed method's effectiveness comprehensively.

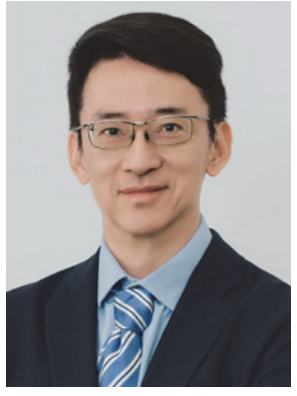

**Jen-Hao Teng (SM’11)** received his BS, MS, and Ph.D. in electrical engineering from National Sun Yat-Sen University, Kaohsiung, Taiwan, in 1991, 1993, and 1996, respectively. He was with I-Shou University from 1998 to 2010. He has been with National Sun Yat-Sen University since 2011. He is a Professor in the Department of Electrical Engineering at National Sun Yat-sen University, Kaohsiung, Taiwan.

His current research interests include cyber-physical power systems, smart grid resilience, advanced distribution automation, renewable energy integration, solid-state transformers, hybrid energy storage systems, and AI data center power architectures.

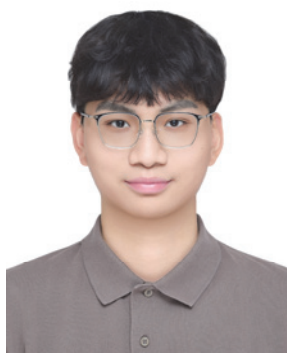

**Han-Cheng Wu** is working toward a Ph.D. in the Department of Electrical Engineering at National Sun Yat-Sen University, Kaohsiung, Taiwan.

His research interests include power electronics, conversion-efficiency enhancement, renewable energy systems, PV array configuration optimization, and power-reserve control.

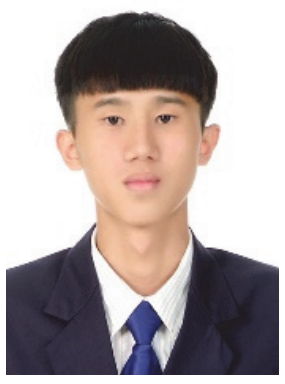

**Chun-Wei Cheng** received his M.S. degree from the Department of Electrical Engineering at National Sun Yat-Sen University, Kaohsiung, Taiwan, in 2025.

His current research interests include the design and applications of wireless power transfer and maximum power tracking techniques for photovoltaic generation systems.